\documentclass[12pt,a4paper]{article}

\usepackage{amssymb}
\usepackage[dvips]{color}
\usepackage[centerlast,footnotesize]{caption2}
\usepackage{float}

\usepackage{multirow}
\usepackage{booktabs}
\usepackage{latexsym}
\usepackage{amsmath}
\usepackage{amsbsy}
\usepackage{bbm}
\usepackage{epsfig}
\usepackage{graphicx}
\usepackage{latexsym}
\usepackage{euscript}
\usepackage{amsfonts}
\usepackage{mathtools}
\usepackage{braket}
\usepackage{simplewick}
\usepackage{amsmath}
\usepackage{amssymb}
\usepackage{dsfont}
\usepackage{slashed}
\usepackage{verbatim}

\newcommand{\lapprox}{\raisebox{-0.5ex}{$\
\stackrel{\textstyle<}{\textstyle\sim}\ $}}
\newcommand{\gapprox}{\raisebox{-0.5ex}{$\
\stackrel{\textstyle>}{\textstyle\sim}\ $}}

\usepackage{graphicx}
\newcommand{\One}{1\kern-4.5pt1}

\newcommand{\be}{\begin{equation}}
\newcommand{\ee}{\end{equation}}

\def\lesim{${\lower 2pt\hbox{$\scriptstyle
<$}\atop\raise 4pt\hbox{$\scriptstyle\sim$}}$} 
\def\grsim{${\lower2pt\hbox{$\scriptstyle >$} \atop\raise4pt\hbox 
{$\scriptstyle\sim$}}$} 

\begin{document}
\begin{center}
\begin{flushright}
December 2026
\end{flushright}
\vskip 10mm
{\LARGE
Large-$N$ Treatment of Inhomogeneous Phases in the Gross-Neveu-Wilson Model
at
Non-Zero Charge Density
}
\vskip 0.3 cm
{\bf Simon Hands}
\vskip 0.3 cm
{\em  Department of Mathematical Sciences, University of Liverpool,\\
Liverpool L69 3BX, United Kingdom.}
\end{center}

\vskip 1.3 cm
\noindent
{\bf Abstract:} 
The effective action for the Gross-Neveu-Wilson model, namely the lattice
regularisation of the Gross-Neveu model with Wilson fermions, is evaluated in
the large-$N$ limit in 
1+1$d$ on an anisotropic lattice close to the continuous time limit,
for non-vanishing chemical potential $\mu$. Coupling strengths
are chosen so that the vacuum state corresponds either to a symmetry-protected
topological phase characterised by non-vanishing Zak phase, or to a
parity-violating Aoki phase characterised by a non-vanishing pseudoscalar
condensate. For a spatial lattice of $L$ sites with $L$ prime and periodic
boundary conditions, the resulting
free energy on the central band $ma=-1$ is minimised by 
spatially inhomogeneous states specified by either plane wave chiral spiral 
or staggered Aoki condensates.  The corresponding charge density profile is
distinct from the orthodox picture of a singly-charged soliton localised
on a condensate kink. For even $L$ by contrast, the only non-saturated state found is an
incompressible staggered Aoki phase, suggesting that the parity of $L$ has a crucial impact on
ground state properties. Comparison is drawn with previous results found
using a Matrix Product State variational {\em Ansatz\/}.

\vspace{0.5cm}


\newpage
\section{Introduction \& Motivation}

The spontaneous breaking of symmetry under spatial translation leading to
crystallisation is a phenomenon which should in principle be describable using
{\it ab initio\/} quantum field theory. Two examples discussed
in nuclear physics arise either from condensation of Cooper pairs with non-zero
momentum in isospin asymmetric dense degenerate quark
matter~\cite{Alford:2000ze}, or from 
a phase-modulated chiral condensate forming spiral structures in dense confined
quark matter~\cite{Kojo:2009ha}. In either case the underlying field theory is
QCD in 3+1$d$, and inevitably some simplifying assumptions have to be made in
investigating such phases. Controlled calculations describing crystallisation do
exist, however, in simpler field theories in lower dimensions. The Gross-Neveu
(GN) model~\cite{Gross:1974jv} is a theory of interacting relativistic fermions
tractable in limit where the number of fermion species $N$ becomes large; 
a semi-classical treatment shows that kinks
in the chiral condensate order parameter $\langle\bar\psi\psi(x)\rangle$ are
associated with solitons carrying fermion charge~\cite{Dashen:1975xh}. Such
kinks were later identified in pioneering lattice field theory calculations made with finite
$N$ and $\mu\not=0$~\cite{Karsch:1986hm}.

Crystalline states can be conceived of as periodic arrays of kinks and
anti-kinks, with wavenumber depending on $\mu$. 
This picture was first developed in the large-$N$ limit in the 1+1$d$ GN
model with both U(1)~\cite{Schon:2000he,Ohwa:2001xh,Basar:2009fg} and
Z$_2$~\cite{Thies:2003br} global symmetries. Large-$N$ treatments were also
explored using lattice regularisations~\cite{deForcrand:2006zz}, where the issue
of the survival of spatially-inhomogeneous phases in the continuum limit was
raised. Subsequently Narayanan~\cite{Narayanan:2020uqt} used a lattice treatment
of the large-$N$
GN model to find that the crystal survives the continuum limit in
1+1$d$ but not in 2+1$d$, corroborating studies
using continuum-based regularisations~\cite{Buballa:2020nsi}.
Lattice simulations of both  Z$_2$~\cite{Lenz:2020bxk} and
U(1)~\cite{Lenz:2021kzo} models with finite $N$ in 1+1$d$
confirm the existence of inhomogeneous phases, but with the extent of the
crystalline region reduced by quantum fluctuations. 

A fresh approach was presented in \cite{Cerezo-Roquebrun:2025zhu}, which applied
variational Hamiltonian lattice field theory with a Matrix
Product State (MPS) {\em Ansatz\/} to a variant
of the GN model defined using Wilson's fermion formulation. In what follows this
will be referred to as the Gross-Neveu-Wilson (GNW) model, to be described more
fully in Sec.~\ref{sec:formulation} below.  For sufficiently
large self-coupling the model breaks parity symmetry spontaneously via a
non-vanishing bilinear condensate
$\langle\bar\psi\gamma_5\psi\rangle\not=0$~\cite{Eguchi:1983gq,Aoki:1983qi}. 
The parity-violating phase, also found in lattice QCD with Wilson fermions, is
known as the {\em Aoki phase\/}.
However at weaker coupling the model has attracted more recent interest because
for a certain range of mass parameter it
supports an interacting  symmetry-protected topological (SPT) phase, analagous to that of the
paradigmatic Chern insulator, characterised by a non-vanishing Zak phase
expressed as the integral of the ground state Berry connection over the Brillouin zone, and
signalled by the presence of zero modes localised at the system edges~\cite{Bermudez:2018eyh}. 
The lattice-regularised model is of interest away from the
continuum limit; it can be reformulated as a Creutz-Hubbard ladder of two
cross-linked atom chains, and is potentially quantum-simulable.

The MPS calculations of \cite{Cerezo-Roquebrun:2025zhu} explored the $N=1$ GNW model
away from half-filling, equivalent to $\mu\not=0$, in both grand canonical and
canonical approaches, focussing on the vicinity of the ``central band'' $ma=-1$
where the scalar bilinear condensate $\langle\bar\psi\psi\rangle$ vanishes.
Evidence was found for inhomogeneous phases with varying wavenumber $k$, but 
with the largest region of the phase
diagram corresponding to the maximal wavenumber $k_{\rm max}=\pi$, or
equivalently a staggered Aoki condensate $\Pi(x)\propto(-1)^x$.
Moreover the underlying condensate is not a kink -- anti-kink
array but rather a succession of kinks in independent domains separated by a fragmentation of the
underlying Hilbert space, hinting at a quite distinct origin for inhomogeneity.

Reference~\cite{Cerezo-Roquebrun:2025zhu} also presented large-$N$
predictions for the phase structure of the central-band 1+1$d$ GNW model in
the Hamiltonian limit obtained by summing the large-$N$ effective potential over 
Matsubara modes. The treatment was incomplete because only
homogeneous scalar and pseudoscalar condensation channels were considered.
The current paper aims to remedy this and complement the MPS findings of
\cite{Cerezo-Roquebrun:2025zhu} via a large-$N$ calculation  of the effective
action in the presence of a plane wave ``chiral spiral'' {\em Ansatz\/} for the
condensate given in Eq.~(\ref{eq:chiral_spiral}) below. We will use the method
for an $L$-site lattice 
originally set forward in \cite{Narayanan:2020uqt} which by choosing $L$ prime
is able to reduce the computation required to the numerical evaluation of the determinant
of a $4\times4$ matrix, defined as the matrix product of $L$ elementary
components lying in separate momentum sectors. 
Since the method is rooted in Euclidean field theory, we are unable
to work directly in the Hamiltonian limit, but rather choose an anisotropic lattice with
$a_s\gg a_t$.

The rest of the paper is set out as follows. Sec.~\ref{sec:formulation}
introduces the lattice GNW model and the associated chiral spiral {\em
Ansatz\/}, outlines the method to compute the large-$N$ effective action for $L$
prime, and
identifies two important discrete symmetries. Sec.~\ref{sec:calibration}
presents: a calibration of the coupling parameter $g^2$ against
that of \cite{Cerezo-Roquebrun:2025zhu}; the effect of varying anisotropy 
$\xi=a_s/a_t$; and evidence for the chiral spiral {\em
Ansatz\/} yielding  a lower free energy than the homogeneous state. Systematic
minimisation of the free energy is next used to elucidate the
phase structure for $ma=-1$ and fixed coupling $g^2$ as $\mu$ is
varied,  as presented in Sec.~\ref{sec:SPT} for $g^2<g_c^2$ and Sec.~\ref{sec:Aoki}
for $g^2>g_c^2$, where $g_c^2$ is the critical coupling separating SPT and Aoki
phases at $\mu=0$. In order to elucidate further the nature of the
inhomogeneous phases explicit calculations of the charge density profile
$\rho(x)$ are presented in Sec.~\ref{sec:profiles}, along with profiles of the associated
bilinear condensates. Finally in Sec.~\ref{sec:Leven} attention is switched to
even $L$, this time assuming a staggered Aoki condensate, and it is
shown that in the inhomogeneous regime 
the resulting free energy density lies below all cases found with $L$
odd. The implications, and a comparison with the MPS results of
\cite{Cerezo-Roquebrun:2025zhu}, are set out in Sec.~\ref{sec:discussion}. Some
technical details relating to $L$ prime are given in
Appendix~\ref{app:det} and relating to $L$ even in Appendix ~\ref{app:psitoq}.

\section{Formulation, Methodology \& Symmetries}
\label{sec:formulation}
The lattice model studied in this paper derives from the continuum version of the Gross-Neveu model 
in two Euclidean dimensions~\cite{Gross:1974jv} with a U(1) global chiral symmetry, with Lagrangian
density:
\begin{equation}
{\cal L}_{\rm
GN}=\sum_{i=1}^N\bar\psi_i(\partial\!\!\!/\,+m+\sigma+i\gamma_5\pi)\psi_i+{N\over2g^2}(\sigma^2+\pi^2).
\end{equation}
Here $\psi_i,\bar\psi_i$ describe $N$ flavors of Dirac fermion, $m$ is a bare
mass, and $\sigma,\,\pi$ are respectively scalar, pseudoscalar auxiliary boson
fields, which can be integrated out to yield an equivalent four-fermion interaction 
$-{g^2\over2N}[(\bar\psi\psi)^2-(\bar\psi\gamma_5\psi)^2]$.
When transcribing to the lattice, the outcome depends sensitively on which
fermion discretisation is chosen. We use Wilson's prescription, first
examined using large-$N$ techniques in \cite{Eguchi:1983gq}. 
For mass parameter $-2<ma<0$ and sufficiently strong coupling the model manifests an {\em Aoki
phase}~\cite{Aoki:1983qi} where parity is
spontaneously broken by a condensate $\Pi\equiv\langle\pi\rangle\not=0$; in
Hamiltonian formulation the
weakly-coupled phase below the Aoki region has been shown to support a
symmetry-protected topological (SPT) phase characterised by a non-vanishing Zak
phase~\cite{Bermudez:2018eyh}. This behaviour is sufficiently distinct from that
of
versions using fermions with a chiral symmetry to merit a name change --
we will refer to the Gross-Neveu-Wilson (GNW) model.

We will work on a Euclidean lattice of $L\times L_T$ points, with spatial
lattice spacing $a$ and temporal lattice spacing $a_t=a/\xi$, such that the temporal
extent, equivalent to the inverse temperature, is $T^{-1}=aL_T/\xi$.
The lattice action is most conveniently written in momentum space:
\begin{eqnarray}
S&=&\sum_{k,q} \bar\Psi(k)\left[ia\gamma_0\sin({k_0a\over\xi}-i{\mu
a\over\xi})+{a\over\xi}[i\gamma_1\sin(k_1a)+1-\cos(k_1a)]+{ma^2\over\xi}\right]\Psi(k)\nonumber\\
&+&{a^2\over\xi}\bar\Psi(k)\left(\Sigma(q)+i\gamma_5\Pi(q)\right)\Psi(k-q)+{a^2\over\xi}{N\over2g^2}(\Sigma^2(q)+\Pi^2(q)).
\label{eq:action}
\end{eqnarray}
Here $\mu$ is the fermion chemical potential. The continuous time limit needed to make contact with
a Hamiltonian treatment requires $\xi\to\infty$.
With translationally-invariant boundary conditions the momentum modes
are specified by
\begin{equation}
k_1={2\pi n_1\over La},\,n_1=0,1,\ldots,L-1;\;\;\;k_0={\pi(2n_0+1)\xi\over
L_Ta},\,n_0=0,1,\ldots,L_T-1.
\end{equation}
In contrast to orthodox 
lattice field theory we have omitted a term proportional to
$1-\cos(k_0a/\xi)$ which would eliminate time doublers, but also induce an
additive renormalisation to the coupling $g^2$ as discussed in
\cite{Bermudez:2018eyh}. As argued in \cite{Narayanan:2020uqt}, time doublers
make essentially no difference to the large-$N$ limit beyond some factors of two
which are easily corrected if required.
The bosonic auxiliary fields $\Sigma,\Pi$ obey periodic boundary conditions in
the temporal direction, although in this study we will assume static fields
with $q_0=0$. Finally the $2\times2$ Dirac matrices are specified to be
hermitian Pauli matrices:
\begin{equation}
\gamma_0=\sigma_1;\;\;\gamma_1=\sigma_2;\;\;\gamma_5=\sigma_3.
\end{equation}

For $N\to\infty$ the path integral can be evaluated using a saddle
point approximation assuming a static auxiliary field background.
First consider homogeneous condensate fields $\Sigma(q)=\Sigma_0\not=0$,
$\Pi(q)=\Pi_0\not=0$. In this case the fermionic part of the action is diagonal
in the $k$-modes, and using the identity ${\ln}({\rm det})\equiv{\rm tr}(\ln)$
the effective action density (ie. action per site, with lattice units
$a=1$) can be written
\begin{eqnarray}
\tilde s_0&=&{\beta\over2}(\Sigma_0^2+\Pi_0^2)\nonumber\\
&-&{1\over LL_T\xi}\sum_k\ln\left[
\sin^2\left({{k_0-i\mu}\over\xi}\right)+
{\sin^2(k_1)\over\xi^2}+\left({{1-\cos
k_1+m+\Sigma_0}\over\xi}\right)^2+{\Pi_0^2\over\xi^2}\right].
\label{eq:s0}
\end{eqnarray}
with the shorthand $\beta=N/g^2$. In the continuous time 
limit $\xi\to\infty$ Equation (\ref{eq:s0}) reproduces all
large-$N$ results
obtained to date~\cite{Cerezo-Roquebrun:2025zhu}, 
identifying $s_0$ with the effective potential $V_{\rm eff}(\Sigma,\Pi)$.

The case with inhomogeneous $\Sigma,\Pi$ is more delicate. 
We will assume a ``chiral spiral'' ($\chi$S) {\em Ansatz} indexed by an integer $q$:
\begin{equation}
\Sigma(x_1)=\Sigma_q\sin\left({{2\pi qx_1}\over L}\right);\;\;\;
\Pi(x_1)=\Pi_q\cos\left({{2\pi qx_1}\over L}\right).
\label{eq:chiral_spiral}
\end{equation}
To make progress we follow the
treatment of the model formulated with naive fermions by
Narayanan~\cite{Narayanan:2020uqt}. 
$L$ is chosen to be prime, and we define 
\begin{equation}
D_j(k_0)=D(k_0,\tilde k_j)
\end{equation}
where $D$ is the diagonal kernel  of the fermion bilinear appearing between
square brackets in (\ref{eq:action}), and  the 
spatial momenta $\tilde k_j=2\pi jq/L$ with $j=0,\ldots,L-1$.
The fermion matrix is then block-diagonal
in sectors labelled by $k_0$, with each block of the form
\begin{equation}
{\tiny
D_c\equiv\left(\begin{matrix}
D_0 & {i\over2}[-\Sigma_q+\gamma_5\Pi_q] & 0 &  0 & \cdots & 0 &
{i\over2}[\Sigma_q+\gamma_5\Pi_q] \\
{i\over2}[\Sigma_q+\gamma_5\Pi_q] & D_1 & {i\over2}[-\Sigma_q+\gamma_5\Pi_q] & 0
& \cdots & 0 & 0 \\
0 & {i\over2}[\Sigma_q+\gamma_5\Pi_q] & D_2 & {i\over2}[-\Sigma_q+\gamma_5\Pi_q]
& \cdots & 0 & 0 \\
\vdots & \vdots & \vdots & \vdots & \ddots & \vdots & \vdots \\
{i\over2}[-\Sigma_q+\gamma_5\Pi_q] & 0 & 0 & 0 & \cdots &
{i\over2}[\Sigma_q+\gamma_5\Pi_q] & D_{L-1}\\
\end{matrix}\right)}
\label{eq:matrix}
\end{equation}
Insisting on prime $L$ ensures each row and each column of (\ref{eq:matrix})
corresponds to a unique, distinct spatial mode. The effective action density is then
\begin{equation}
s_q={\beta\over4}(\Sigma_q^2+\Pi_q^2)
-{1\over LL_T\xi}\sum_{k_0}\ln[{\rm det}D_c(k_0,\Sigma_q,\Pi_q)]
- \tilde s_0(m,L,L_T,\xi;\Pi_0=\Sigma_0=\mu=0).
\label{eq:sq}
\end{equation}
where the subtraction of $\tilde s_0$ facilitates comparison of results obtained
using different $L, L_T,\xi$. 
The extra factor multiplying the squared condensates compared to (\ref{eq:s0}) arises due
to $\overline{\sin^2\theta}=\overline{\cos^2\theta}={1\over2}$ following
averaging along $x_1$.

The determinant of $D_c$ is evaluated using the formula
\begin{eqnarray}
{\rm det}D_c&=&(1-\delta_q^2)^L\Biggl\{
-\left(1-\left({\Pi_q\over2}\right)^{2L}\right)^2-\left(-{\Pi_q\over2}\right)^L{\rm
tr}(\bar T+\tilde T)\nonumber\\
&+&{1\over2}\left[
{\rm det}(\bar T-\mathbbm{1}_4)+{\rm det}(\bar T+\mathbbm{1}_4)\right]\Biggr\}.
\label{eq:detDc}
\end{eqnarray}
with the $4\times4$ matrices $\bar T,\tilde T$ defined by
\begin{equation}
\bar T=\bar T_{L-1}\bar T_{L-2}\dots \bar T_0;\;\;\;\bar T_j=\left(\begin{matrix}
-i\left(\begin{matrix} {1\over{1-\delta_q}} & 0\cr 0 &
-{1\over{1+\delta_q}}\end{matrix}\right)D_j &
-{\Pi_q^2\over4}\left(\begin{matrix} {{1+\delta_q}\over{1-\delta_q}} & 0\cr 0 &
{{1-\delta_q}\over{1+\delta_q}}\end{matrix}\right) \cr
\mathbbm{1}_2 & 0\end{matrix}\right)\label{eq:Tbar}
\end{equation}
and
\begin{equation}
\tilde T=\tilde T_0\tilde T_1\ldots\tilde T_{L-1};\;\;\;\;\tilde T_j=\left(\begin{matrix}
0 & {\Pi_q^2\over4}\cr
-\left(\begin{matrix} {{1-\delta_q}\over{1+\delta_q}} & 0\cr 0 &
{{1+\delta_q}\over{1-\delta_q}}\end{matrix}\right) & 
-i\left(\begin{matrix} {1\over{1+\delta_q}} & 0 \cr 0 &
-{1\over{1-\delta_q}}\end{matrix}\right)D_j\end{matrix}
\right),
\label{eq:tildeT}
\end{equation}
with the ratio $\delta_q=\Sigma_q/\Pi_q$ assumed less than one.
A proof is given in Appendix~\ref{app:det}, where it is also shown that the
resulting $s_q$ (\ref{eq:sq}) is real.

Even using (\ref{eq:detDc}), the numerical evaluation of 
(\ref{eq:sq}) requires enhanced precision arithmetic.
Reality of $s_q$, signalled by a very small, insignificant  imaginary part is a
necessary but not sufficient condition for numerical stability. We used the
{\tt mpmath} library called from python~\cite{mpmath}; most of the results presented
were obtained using arithmetic to 80 decimal places. 

It will prove useful to specify two important discrete symmetries of the action
(\ref{eq:action}):
\begin{itemize}

\item{\bf Parity:}
In 1+1$d$ this corresponds to an inversion of of the spatial axis
$x_1\mapsto-x_1$. The fields transform as
\begin{eqnarray}
\psi(k_0,k_1)&\mapsto&\gamma_0\psi(k_0,-k_1);\;\;\;
\bar\psi(k_0,k_1)\mapsto\bar\psi(k_0,-k_1)\gamma_0;\nonumber\\
\Sigma(q_1)&\mapsto&\Sigma(-q_1)\;\;\;\;\;\;\;\;
\Pi(q_1)\mapsto-\Pi(-q_1)
\label{eq:parity}
\end{eqnarray}
Parity is spontaneously broken by any pseudoscalar condensate
$\Pi_q\not=0$ - the case $q=0$ is the Aoki phase. The term proportional to $\Sigma_q$ in the chiral
spiral Ansatz  (\ref{eq:chiral_spiral}) also changes sign under parity - leaving
the spiral translated by half a wavelength but with unaltered helicity.

\item{\bf Central Band Symmetry (CBS):}
The large-$N$ solution of the GNW model at $\mu=0$ has $\Sigma_0\not=0$ almost
everywhere, except along the line $ma=-1$. This is due to the following discrete
symmetry of (\ref{eq:action}):
\begin{eqnarray}
\psi(k_0,k_1)&\mapsto&\gamma_1\psi(k_0,k_1+\pi);\;\;\;
\bar\psi(k_0,k_1)\mapsto-\bar\psi(k_0,k_1+\pi)\gamma_1;\nonumber\\
\Sigma(q_1)&\mapsto&-\Sigma(q_1)\;\;\;\;\;\;
\Pi(q_1)\mapsto\Pi(q_1);\;\;\;\;ma\mapsto-2-ma\label{eq:CBinversion}
\label{eq:CBS}
\end{eqnarray}
Since $m$ is a parameter, then (\ref{eq:CBinversion})
is only a symmetry of the action along the central band $ma=-1$, where it 
is spontaneously broken by any scalar
condensate $\Sigma_q\not=0$. Note that a timelike Wilson term to eliminate time
doublers would break CBS. For $\mu\not=0$ the large-$N$ treatment reported in
\cite{Cerezo-Roquebrun:2025zhu}, which assumed homogeneous condensation, found
a first-order transition $\Sigma_0\to-\Sigma_0$ in the metallic phase as $m$ is varied across the central
band.

\end{itemize}
\section{Results}
This paper is restricted  to the study the behaviour of the GNW model
(\ref{eq:action}) 
with varying $\mu$ along the central band $ma=-1$, by evaluating effective action
densities (\ref{eq:s0}) and (\ref{eq:sq}), and then numerically
minimising in the space of ($\Sigma_q,\Pi_q$) where appropriate. Throughout we
choose $T^{-1}=L_Ta/\xi=48a$, which is sufficiently cool to give confidence that
ground state properties are being probed.

\subsection{Calibration and Evidence for $q,\delta_q\not=0$}
\label{sec:calibration}
\begin{figure}[hbtp]
\begin{center}
    \includegraphics[width=8.5cm]{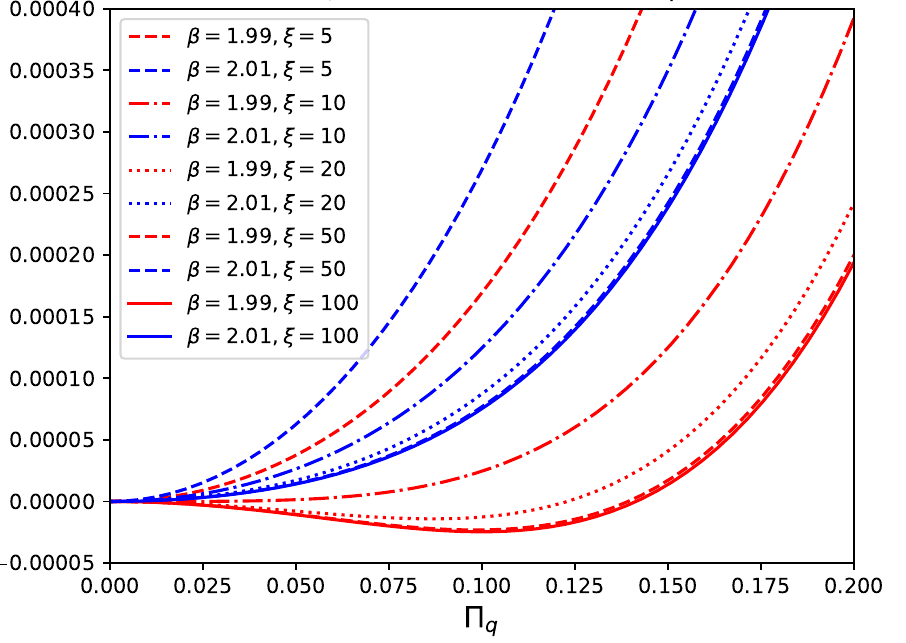}
\caption{Effective action density $s_0$ vs. $\Pi_0$ for $\beta=1.99$ (red),
$2.01$ (blue)}
\label{fig:bisection}
\end{center}
\end{figure}
First we need to calibrate the coupling strength $\beta$.
Fig.~\ref{fig:bisection} plots $s_0$ vs. $\Pi_0$ on
a relatively large system ($L=127$)
with $\mu=0$ and anisotropies $\xi=5,\ldots,100\Rightarrow L_T=240,\ldots,4800$,
demonstrating that the transition from  SPT to Aoki phases, signalled by 
the homogeneous condensate order parameter $\Pi_0\not=0$, takes place as $\beta$ 
decreases across $\beta_c=2$. 
The equivalent transition was found, using large-$N$ techniques in Hamiltonian
formulation in \cite{Cerezo-Roquebrun:2025zhu} (see Fig.~3), to occur
at $g^2/N=2$; the disparity is due to a different normalisation and the 
extra species doubling due to the absence of a timelike Wilson term in
(\ref{eq:action}). In this paper we restrict ourselves to studying just two
$\beta$ values, corresponding to either SPT or Aoki phases at $\mu=0$, and will not concern
ourselves further with the coupling constant normalisation.

The plot confirms that
anisotropy is correctly formulated so that the $\xi\to\infty$
limit is well-defined. Throughout the rest of the  paper the
least expensive 
$\xi=5$ option is used; the apparently large corrections in Fig.~\ref{fig:bisection} are
due to the very fine scale chosen for the vertical axis.
Working with finite $\xi$ results in small quantitative corrections to the
continuous time limit, but appears to have no qualitative impact.

\begin{figure}[hbt]
\begin{center}
    \includegraphics[scale=0.5]{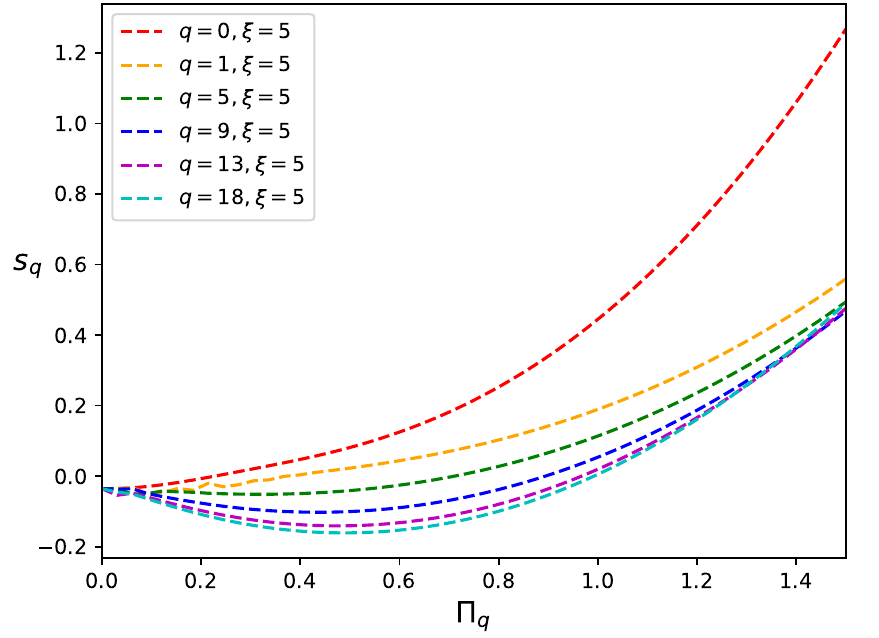}
    \includegraphics[scale=0.5]{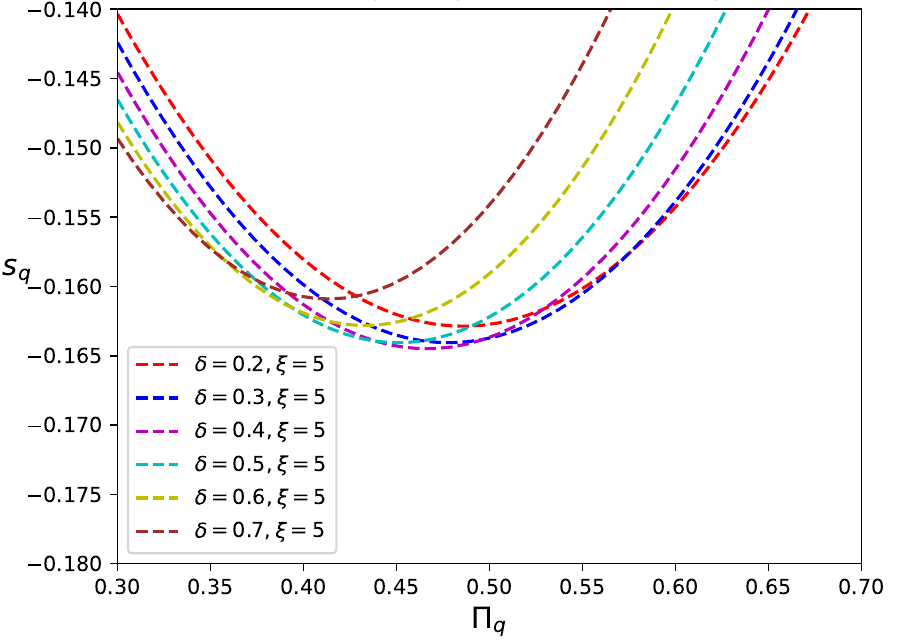}
\caption{(L) Effective action density $s_q$ vs. $\Pi_q$ for various $q$ with $\beta=2.5$, $ma=-1$,
$\mu a=1$, $\Sigma_q=0$; (R)
$s_q$ vs. $\Pi_{q_{\rm max}}$ on the same system for 
various $\delta_{q_{\rm max}}$.}
\label{fig:mu100}
\end{center}
\end{figure}

Next, we studied the effect of $\mu\not=0$ initially with $\beta=2.5$ (ie.
$g^2=0.8g_c^2$),
in the SPT phase on the weak coupling side of
the transition.  Fig.~\ref{fig:mu100}(L) shows $s_q$ on $L=37$ for
various $q$ up to the maximal $q_{\rm max}=(L-1)/2=18$. Initially the $\Sigma$ condensate is
set to zero: $\Sigma_0=0$ is guaranteed by central band symmetry.
Fig.~\ref{fig:mu100} is evidence for the effective action being minimised by
an inhomogeneous $\Pi_{q_{\rm max}}$ condensate.
Fig.~\ref{fig:mu100}(R) shows the impact of permitting a non-zero inhomogeneous
scalar condensate of the form (\ref{eq:chiral_spiral}) parametrised by
$\delta_{q_{\rm max}}$. For
$\mu a=1$ the
effective action is clearly minimised by $\delta_{q_{\rm max}}\approx0.4$.
The {\em Ansatz} (\ref{eq:chiral_spiral}), not considered in \cite{
Cerezo-Roquebrun:2025zhu}, gives a more accurate picture of the GNW ground
state, at least for $L$ prime in the large-$N$ limit.

We will refer to the state with $q=q_{\rm max}, \delta_{q_{\rm max}}\not=0$ as
a {\em staggered chiral spiral\/} (S$\chi$S); it can be written
\begin{equation}
\Pi_{S\chi S}(x)=\Pi_{q_{\rm max}}(-1)^x\cos{\pi x\over L};\;\;\;
\Sigma_{S\chi S}(x)=-\Sigma_{q_{\rm max}}(-1)^x\sin{\pi x\over L}
\label{eq:staggered_chiral_spiral}
\end{equation}
and contains half a spiral
wavelength with the scalar amplitude taking its largest value for $x\approx
L/2$. The staggered chiral spiral only exists for $L$ odd; for even $L$ with
$q_{\rm max}=L/2$ $\Sigma(x)\propto\sin\pi x$ and vanishes at every lattice point. One
might accordingly think that the S$\chi$S is a finite volume
artifact which does not survive the thermodynamic limit $L\to\infty$, but a
comparison of $L=37$ and $L=59$ (not shown) gives
no support for this. We will see below that the distinction between the
S$\chi$S and the state with a purely pseudoscalar inhomogeneous
condensate is genuine.

\subsection{SPT Phase}
\label{sec:SPT}
From now on we present results from numerically minimising
$s_q(\Pi_q,\Sigma_q)$ in the two parameter space defined by
(\ref{eq:chiral_spiral}). We set $m a=-1$ throughout and scan in $\mu$ along two
constant-$\beta$ trajectories, first starting in the SPT phase with $\beta=2.5$.
A separate minimisation is required for each $q\leq
q_{\rm max}$.

\begin{figure}[htbp]
\begin{center}
\includegraphics[scale=0.5]{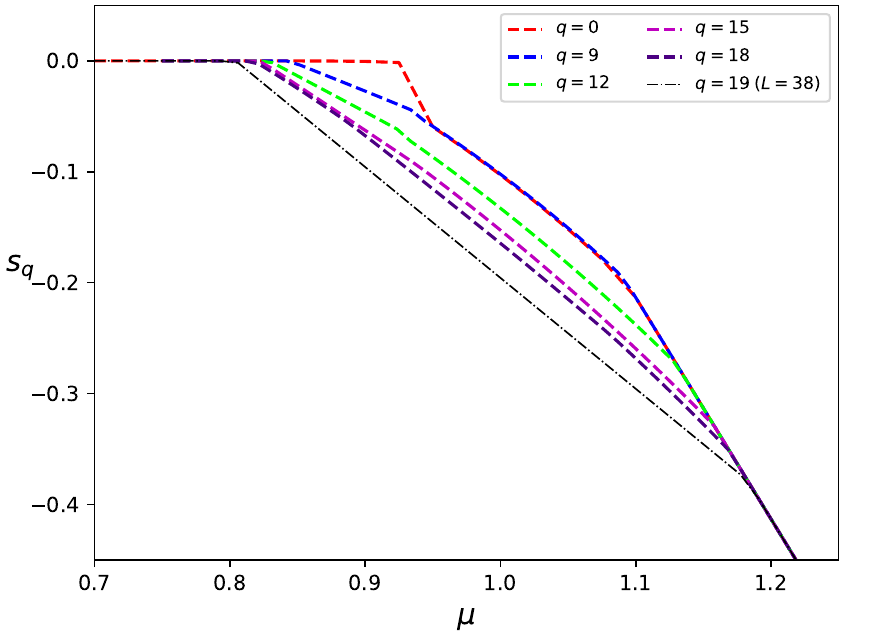}
\includegraphics[scale=0.5]{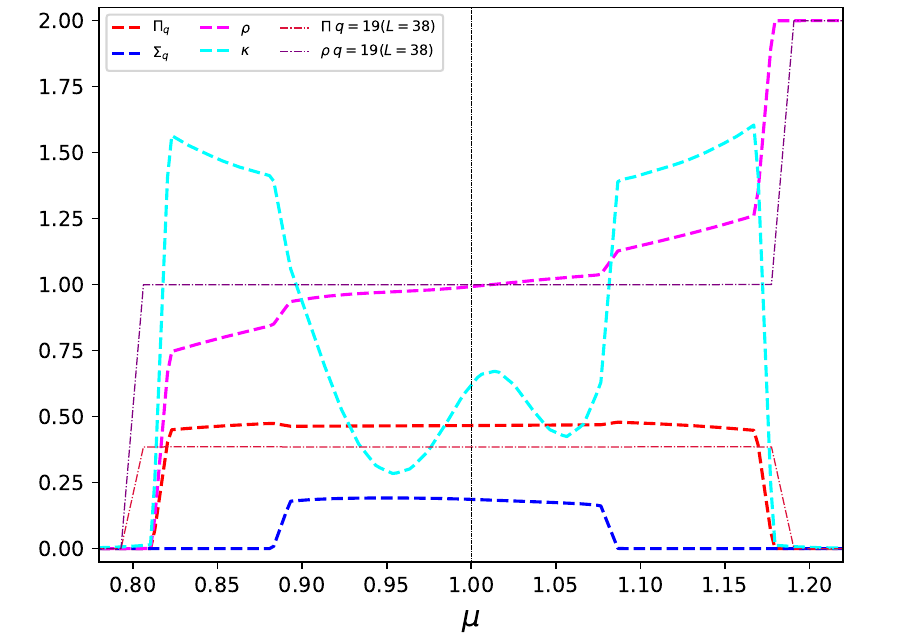}
\end{center}
\caption{(L) Minimum action density $s_q$ vs. $\mu$
for various $q$ for $\beta=2.5$; (R) condensate strengths $\Pi_q,\Sigma_q$,
charge density $\rho$ 
and compressibility $\kappa$ vs. $\mu$ for $\beta=2.5$,  $q=q_{\rm max}$.
Data for $L=38,q=19$, to be discussed in Sec.~\ref{sec:Leven} below is also
plotted using dash-dotted lines.}
\label{fig:beta25}
\end{figure}
The dashed curves in Fig.~\ref{fig:beta25}(L) show $s_q(\mu)$ for various $q$. 
There are
three regimes. For $\mu<\mu_o\approx0.82a^{-1}$ $s_q$ is constant and independent of $q$,
corresponding to the empty or vacuum state. For
$\mu_o<\mu<\mu_{sat}\approx1.17a^{-1}$ $s_q$
decreases monotonically, with $s_{q_{\rm max}}$ shown as a black dashed line 
taking the smallest value; here
the ground state is S$\chi$S. Finally for $\mu>\mu_{sat}$
$s_q$ again becomes $q$-independent; here the state is saturated, with the
maximum occupancy permitted by the Pauli Exclusion Principle.
This is confirmed for the state minimising $s_q$
by Fig.~\ref{fig:beta25}(R), showing the charge density
$\rho$ and compressibility $\kappa$ (in other contexts known as {\em fermion
number susceptibility}) defined by
\begin{equation}
\rho=-{{\partial s_q}\over\partial\mu};\;\;\;
\kappa = {{\partial\rho}\over\partial\mu},
\end{equation}
and estimated numerically using finite difference approximations.
The saturation value $\rho_{sat}=2a^{-1}$, ie. two particles per lattice site,
is due to the presence of time doublers.
The inhomogeneous pseudoscalar condensate
$\Pi_{q_{\rm max}}$ is non-zero for $\mu_o<\mu<\mu_{sat}$, so that parity is
spontaneously broken throughout this region.
However $\Sigma_{q_{\rm max}}\not=0$, signalling the S$\chi$S phase,
only within a narrower
range $0.88a^{-1}\approx\mu_1<\mu<\mu_2\approx1.08a^{-1}$. There exist two regimes
$\mu_o<\mu<\mu_1$ and $\mu_2<\mu<\mu_{sat}$ where $\Pi_{q_{\rm max}}\not=0$ but
$\Sigma_{q_{\rm max}}=0$, signalling the spontaneous breaking of parity
(\ref{eq:parity}) but {\em not\/} central band symmetry (\ref{eq:CBS}).
Fermion occupancy is close to
half-saturation
for $\mu\in(\mu_1,\mu_2)$, but rises more steeply with $\mu$ in the regions
where CBS symmetry is restored, as also signalled by larger values of $\kappa$.
The dimensionless numerical value of $\kappa$ should be
compared with $2/\pi\simeq0.637$ expected for a homogeneous system of two
non-interacting degenerate fermion
species with Fermi velocity $v_F=1$.

\begin{figure}[hbtp]
\begin{center}
    \includegraphics[width=8.5cm]{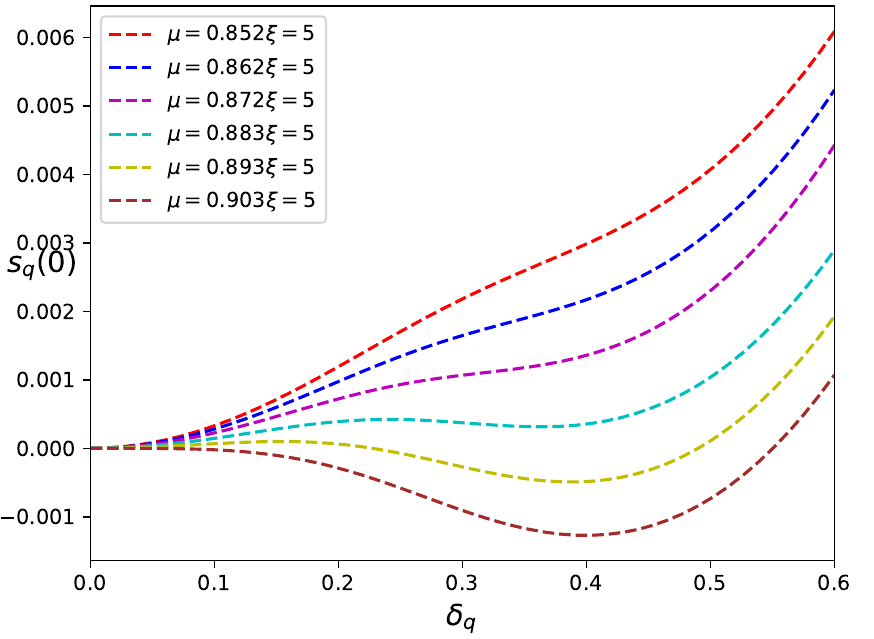}
\caption{Effective action density $s_{q_{\rm max}}(\delta_{q_{\rm
max}})-s_{q_{\rm max}}(0)$ vs. $\delta_{q_{\rm max}}$ for $\beta=2.5$, $ma=-1$,
and various $\mu\approx\mu_1$.}
\label{fig:mu1}
\end{center}
\end{figure}
The transitions at $\mu=\mu_1,\mu_2$ are new predictions --
their first-order nature is confirmed by the scan of $s_{q_{\rm
max}}(\delta_{q_{\rm max}})-s_{q_{\rm max}}(0)$ vs.
$\delta_{q_{\rm max}}$ shown
in Fig.~\ref{fig:mu1}, showing there is a non-zero  activation free energy
needed to effect the transition from the staggered Aoki (SAoki) phase to the S$\chi$S
and {\it vice versa\/},
and therefore a genuine distinction betweeen systems
with odd $L$ and even $L$, with only the former accommodating
spontaneous breaking of CBS. 

\subsection{Aoki Phase}
\label{sec:Aoki}
\begin{figure}[htbp]
\begin{center}
\includegraphics[scale=0.5]{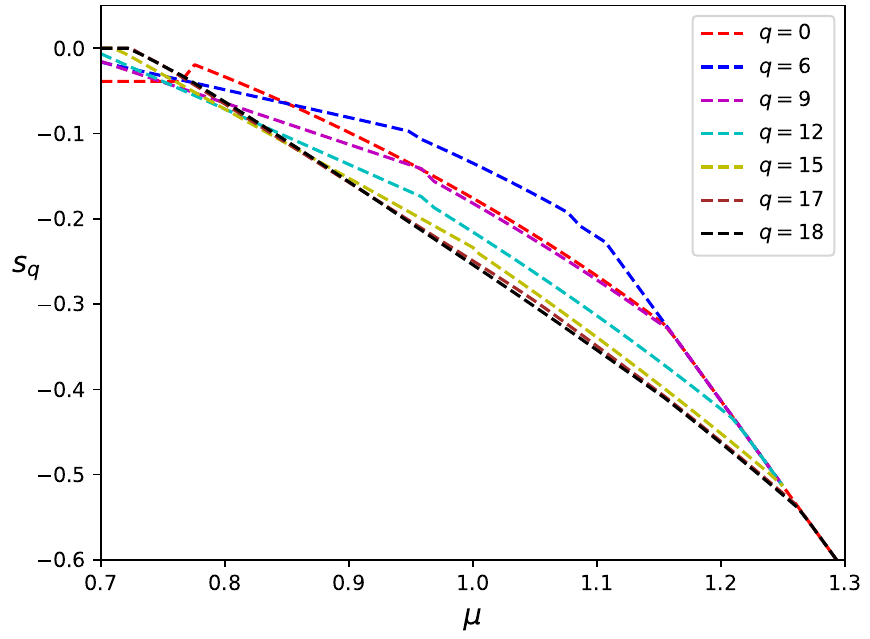}
\includegraphics[scale=0.5]{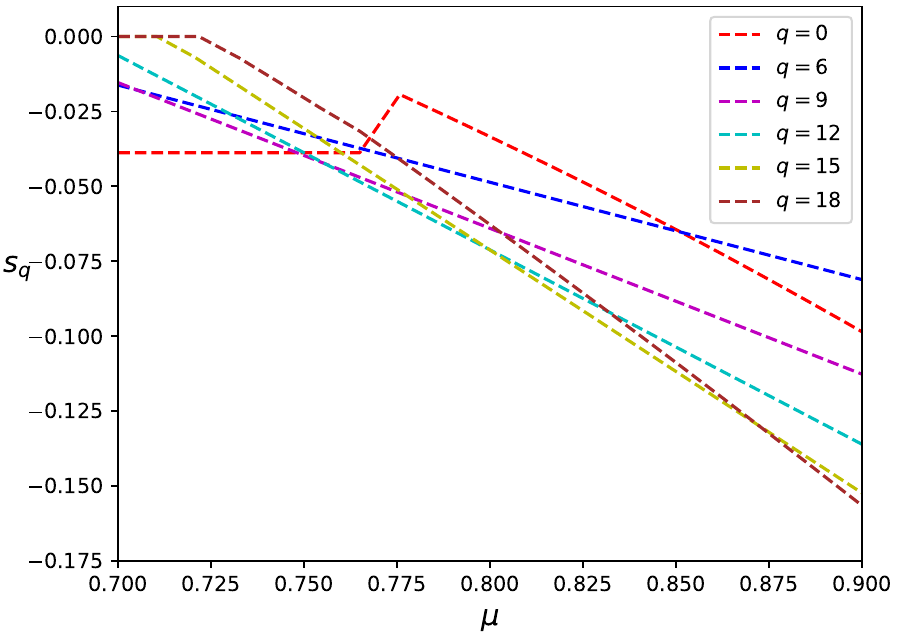}
\end{center}
\caption{(L) Minimum action density $s_q$ vs. $\mu$
for various $q$ for $\beta=1.6$; (R) Blow-up of same figure in the
vicinity of the onset $\mu=\mu_o$}
\label{fig:beta16}
\end{figure}
\begin{figure}[hbtp]
\begin{center}
    \includegraphics[width=8.5cm]{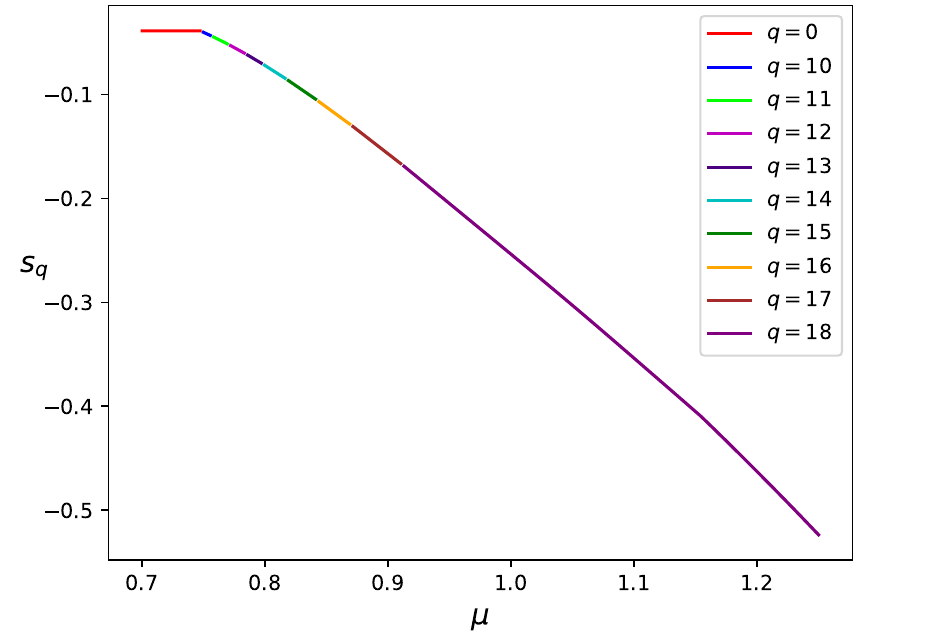}
\caption{Minimum effective action density $s_q$ vs. $\mu$ for $\beta=1.6$,
$ma=-1$, for $L=37$}
\label{fig:GSfreeenergy}
\end{center}
\end{figure}
\begin{figure}[htbp]
\begin{center}
\includegraphics[scale=0.5]{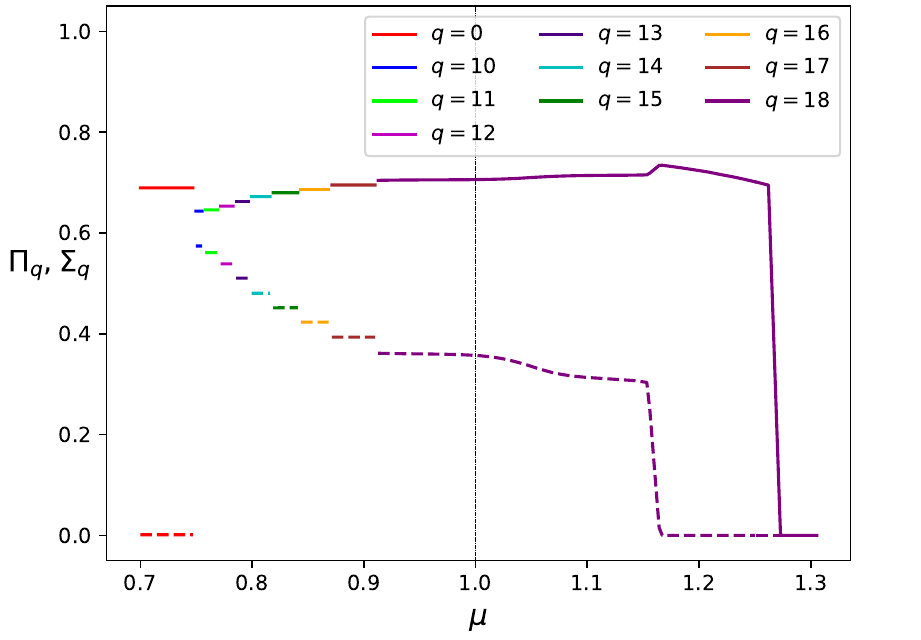}
\includegraphics[scale=0.5]{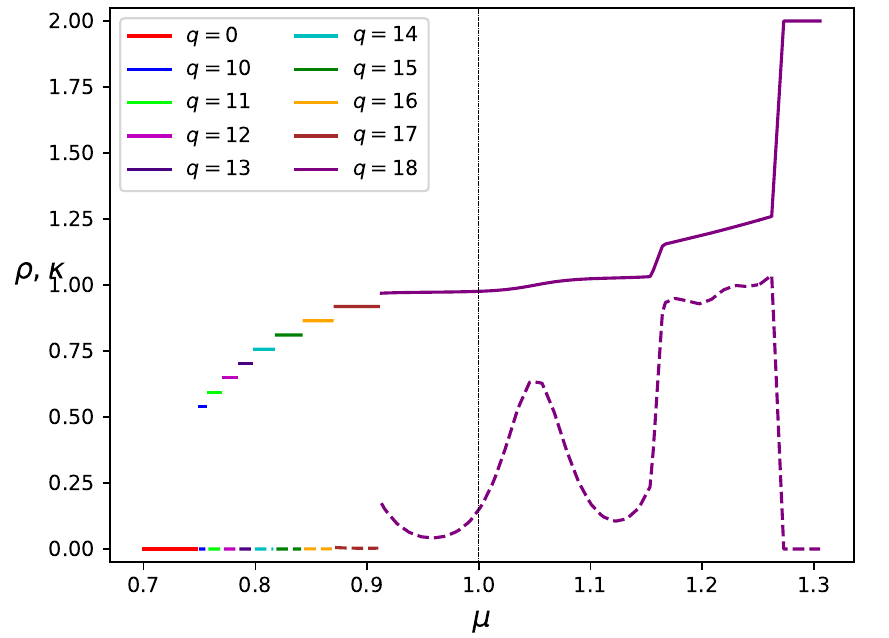}
\end{center}
\caption{(L) Condensates $\Pi_q$ (full), $\Sigma_q$ (dashed); 
(R) density $\rho$ (full) and compressibility $\kappa$ (dashed) vs. $\mu$
for $\beta=1.6$ on $L=37$}
\label{fig:GSbeta16}
\end{figure}

Next we examine a stronger coupling $\beta=1.6$ (ie. $g^2=1.25g_c^2$), 
required for the ground state at $\mu=0$ to be in the
homogeneous Aoki phase. 
Here things differ significantly.
Fig.~\ref{fig:beta16} shows that for $1.0a^{-1}>\mu\gapprox\mu_o$ the free energy is
minimised for $0<q<q_{\rm max}$, and hence that a complete survey of the phase
diagram requires examining all available $q$. The outcome, with different colours denoting
distinct values of  $q$, is shown in Fig.~\ref{fig:GSfreeenergy}.
Corresponding plots for the condensates and for $\rho,\kappa$ are shown in
Fig.~\ref{fig:GSbeta16},
with once again different $q$ in different colours. This time for $\mu<\mu_o$
we find $\Pi_0\not=0$, $\Sigma_0=0$. For $\mu>\mu_o$ each distinct $q\leq q_{\rm
max}$ corresponds
to a different odd number of S$\chi$S half-wavelengths, described by
(\ref{eq:staggered_chiral_spiral}) with $\pi x/L$ replaced by $(2[q_{\rm max}-q]+1)\pi x/L$,
increasing from 1 for $\mu\lapprox1.0a^{-1}$ to 17 for $\mu\approx\mu_o$;
the number of S$\chi$S half-wavelengths is
given by
\begin{equation}
n_{\lambda\over2}=L-2q.
\label{eq:SCS}
\end{equation}
Each distinct $q$ yields
an incompressible plateau, in qualitative agreement with the
MPS results shown in Fig.~5 of~\cite{Cerezo-Roquebrun:2025zhu}.
Our methodology, however, fails to resolve the singularities in $\kappa$
present at each riser in the staircase. The new feature is the
prediction $\Sigma_q\not=0$, which falls from near equality with $\Pi_q$ at the
onset $\mu_o$ to a value roughly $\Pi_q/2$ at $\mu a\simeq1$.

\begin{figure}[htbp]
\begin{center}
\includegraphics[scale=0.5]{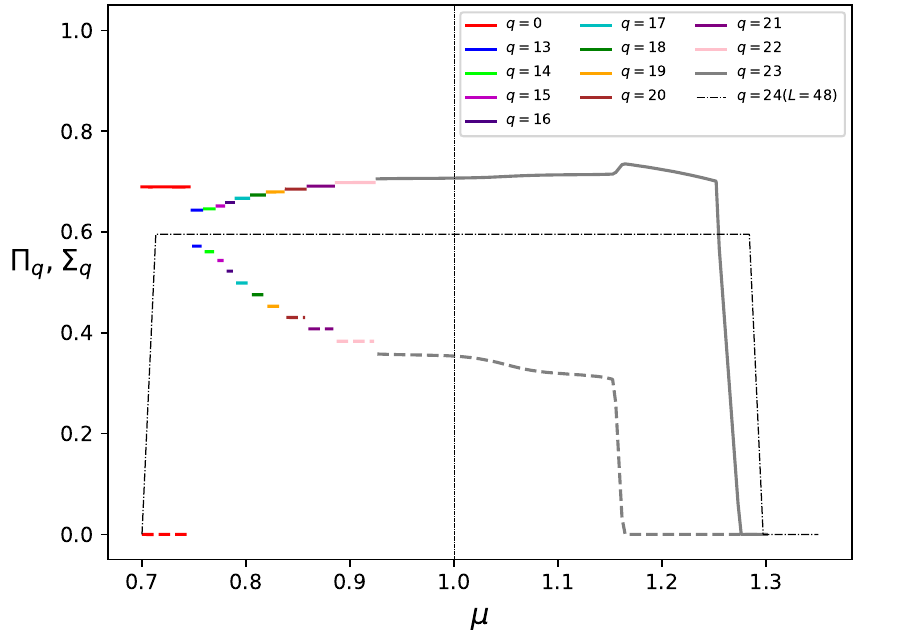}
\includegraphics[scale=0.5]{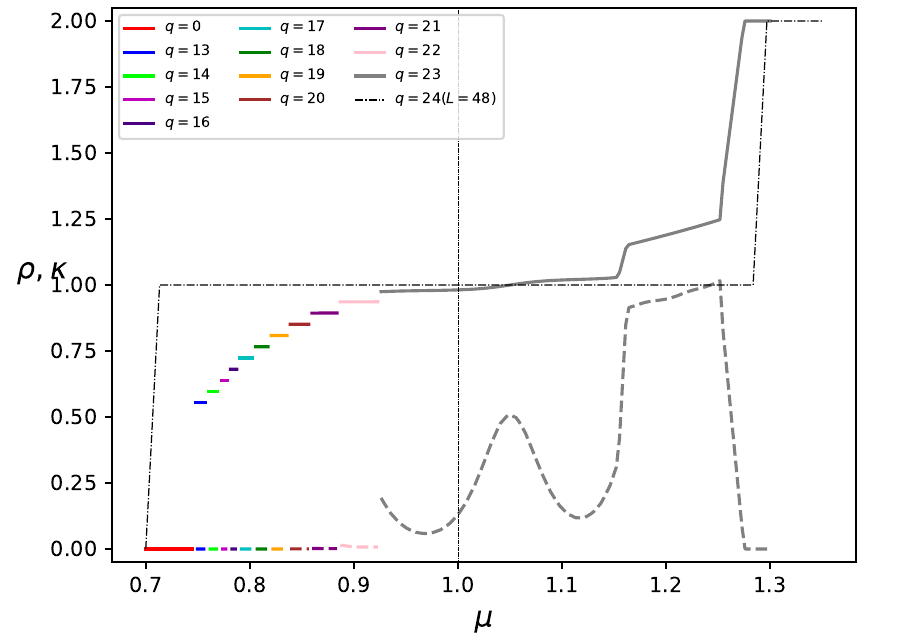}
\end{center}
\caption{Same as Fig.~\ref{fig:GSbeta16} but with
$L=47$.
Data for $L=48,q=24$, to be discussed in Sec.~\ref{sec:Leven} below are also
plotted using dash-dotted lines}
\label{fig:GSbeta1647}
\end{figure}

In the thermodynamic limit $L\to\infty$ it is plausible that the plateaux merge
to form continuous curves for $\mu\in(\mu_o,1.0a^{-1})$ -- this is supported by the plots in
Fig.~\ref{fig:GSbeta1647} obtained with $L=47$.
The greater resolution suggests interesting structure is developing near
onset, where now 21 S$\chi$S half-wavelengths can be accommodated.
Note the minimal $q/L\approx0.27$ for both $L=37,47$.
\begin{figure}[hbtp]
\begin{center}
    \includegraphics[width=8.5cm]{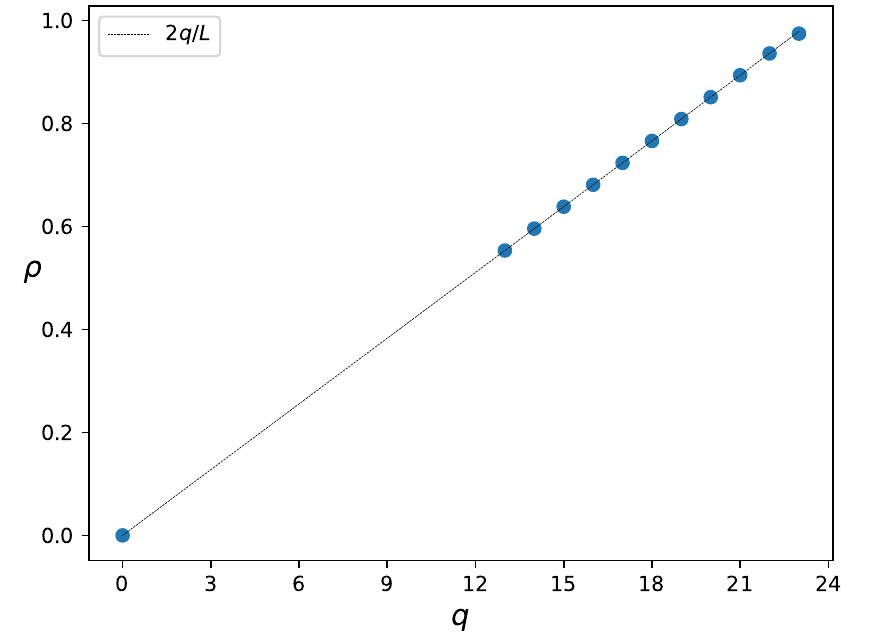}
\caption{Particle density $\rho$ as given by plateau heights in
Fig.~\ref{fig:GSbeta1647} for $\mu a<1$ vs. $q$.}
\label{fig:numbers}
\end{center}
\end{figure}
Finally, Fig.~\ref{fig:numbers} plots the charge density given by the plateau
heights of $\rho(q)$ in the left half of Fig.~\ref{fig:GSbeta1647}(R), 
demonstrating via (\ref{eq:SCS}) a near-exact relation 
\begin{equation}
\rho={2q\over L}\equiv{2\over\lambda_{\chi S}}\;\;\;\Rightarrow\;\;\;
{n_{\lambda\over2}\over L}=1-\rho\equiv{2\over\lambda_{S\chi S}}
\label{eq:chargedensity}
\end{equation}
holding for $\mu\in(\mu_o,1.0a^{-1})$, where we have introduced wavelengths for both
chiral ($\lambda_{\chi S}$) and
staggered chiral ($\lambda_{S\chi S}$) spirals. In the limit $\mu a\to1_-$,
$\lambda_{\chi S}\to2$ and $\lambda_{S\chi S}\to\infty$.
Particle density in this regime is evidently fixed
by the number of wavelengths $\lambda_{\chi S}$ of the regular  chiral spiral
fitting in the box according to (\ref{eq:chiral_spiral}).
The minimal
$q$ is related to the value of the onset density $\rho(\mu_o)$ following the
first-order transition, which in principle is $\beta$-dependent.
Since charge density is entirely determined
by $q$, $\rho(\mu)$ remains constant until $s_{q+1}(\mu)$ crosses $s_q(\mu)$,
implying incompressibility, viz. $\kappa(\mu)=0$. These features will be further
clarified in Sec.~\ref{sec:profiles}.

It remains to discuss the range $\mu a>1$. Qualitatively, it resembles the
situation found at the weaker coupling $\beta=2.5$, but with slightly reduced
compressibility: as $\rho$ rises we
identify first order transitions corresponding to CBS restoration at
$\mu_2a\approx1.16$ and saturation at $\mu_{sat}a\approx1.27$. Close comparison of
the right panes of Figs.~\ref{fig:GSbeta16},\ref{fig:GSbeta1647} suggests the
ringing in $\kappa$ seen in the CBS-restored SAoki phase is a finite volume artifact.

\subsection{Charge Density Profiles}
\label{sec:profiles}
The relation (\ref{eq:chargedensity}) found at $\beta=1.6$ between charge density and condensate
wavenumber can  be clarified via direct
calculation of $\rho(x)\propto{\rm tr}\gamma_0S_F^{-1}(x,x)$ using the fermion
propagator $S_F$ derived from (\ref{eq:action},\ref{eq:chiral_spiral}). 
The propagator is defined by the inverse $M^{-1}$ of the fermion bilinear kernel in the
action (\ref{eq:action}) defined in real
space (in units $a=1$ for convenience):
\begin{eqnarray}
S&=&{1\over2}\bar\Psi(x)\gamma_0[e^{\mu\over\xi}\Psi(x+\hat0)-e^{-{\mu\over\xi}}\Psi(x-\hat0)]\nonumber\\
&+&{1\over2\xi}\bar\Psi(x)[(\gamma_1-\mathbbm{1})\Psi(x+\hat1)-(\gamma_1+\mathbbm{1})\Psi(x-\hat1)+2\Psi(x)]
\nonumber\\
&+&{1\over\xi}\bar\Psi(x)[m+\Sigma(x)+i\gamma_5\Pi(x)]\Psi(x)\equiv\bar\Psi
M\Psi,
\end{eqnarray}
with the auxiliary fields specified by (\ref{eq:chiral_spiral}).
The local fermion charge density is
\begin{equation}
\rho(x)={\xi\over2\xi}\bar\Psi(x)\gamma_0[e^{\mu\over\xi}\Psi(x+\hat0)+e^{-{\mu\over\xi}}\Psi(x-\hat0)]
=-{1\over2}{\rm
tr}[\gamma_0\{e^{\mu\over\xi}M^{-1}_{x,x+\hat0}+e^{-{\mu\over\xi}}M^{-1}_{x,x-\hat0}\}].
\label{eq:local_density}
\end{equation}
The factor of $\xi$ in the numerator of (\ref{eq:local_density}) ensures the
result is expressed in units of
the inverse {\em spatial} lattice spacing.
The matrix inverse is readily calculated to the required
precision via an iterative
conjugate gradient solver. The scalar (${\cal S}=\langle\bar\Psi\Psi\rangle$) and pseudoscalar
(${\cal P}=\langle\bar\Psi i\gamma_5\Psi\rangle$) condensates are calculated
analogously, but the local compressibility $\kappa(x)$ 
given by a more complicated expression is
is ignored for now.

\begin{figure}[htbp]
\begin{center}
\includegraphics[scale=0.45]{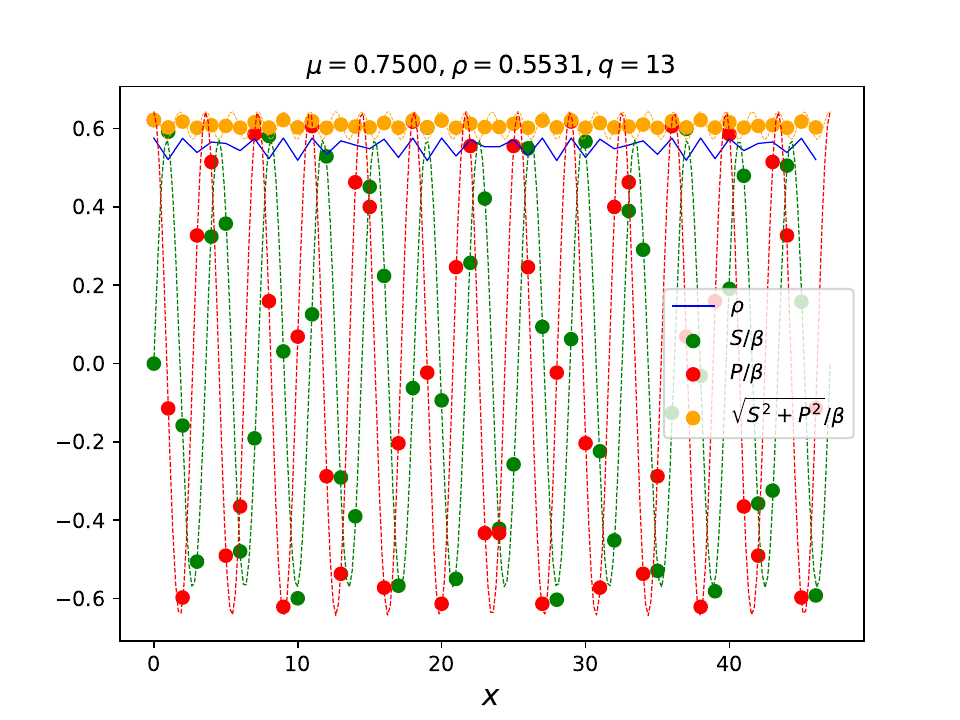}
\includegraphics[scale=0.45]{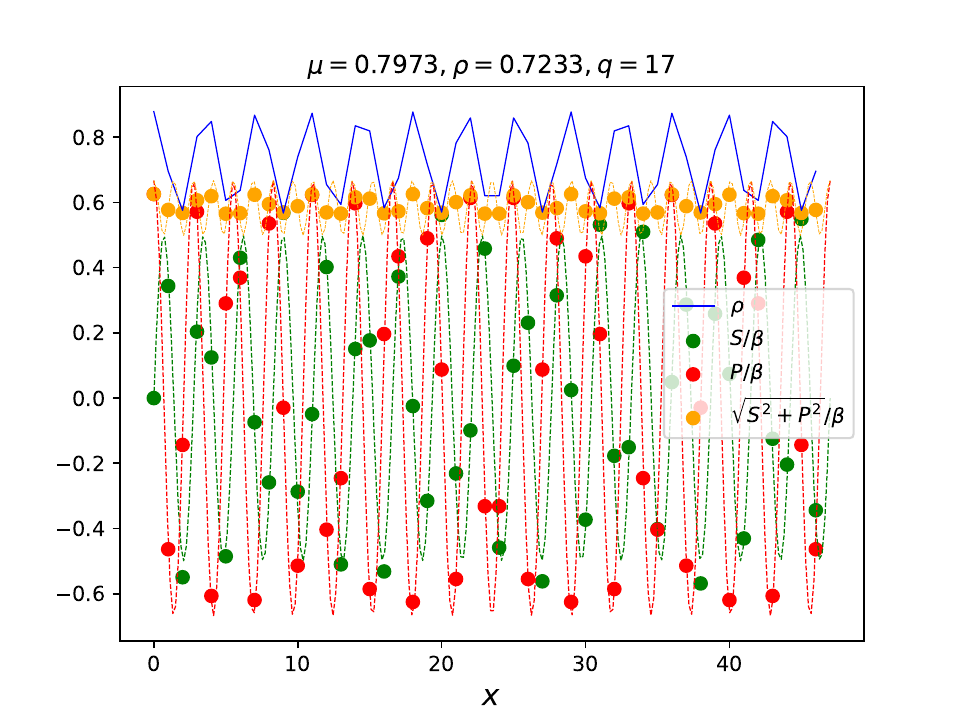}
\end{center}
\vspace{0.5cm}
\begin{center}
\includegraphics[scale=0.45]{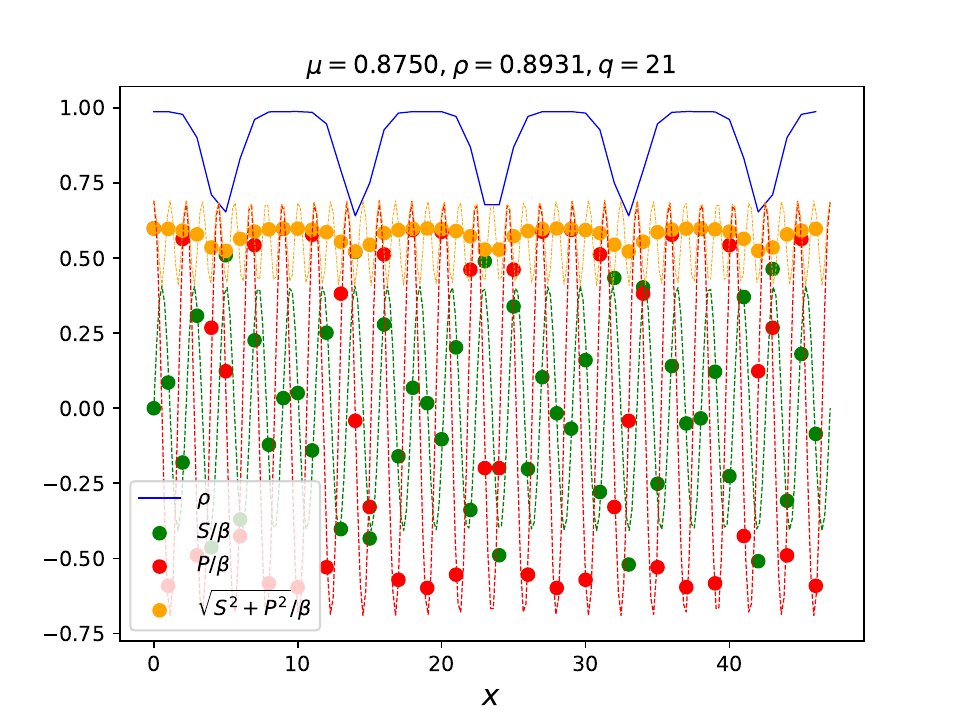}
\includegraphics[scale=0.45]{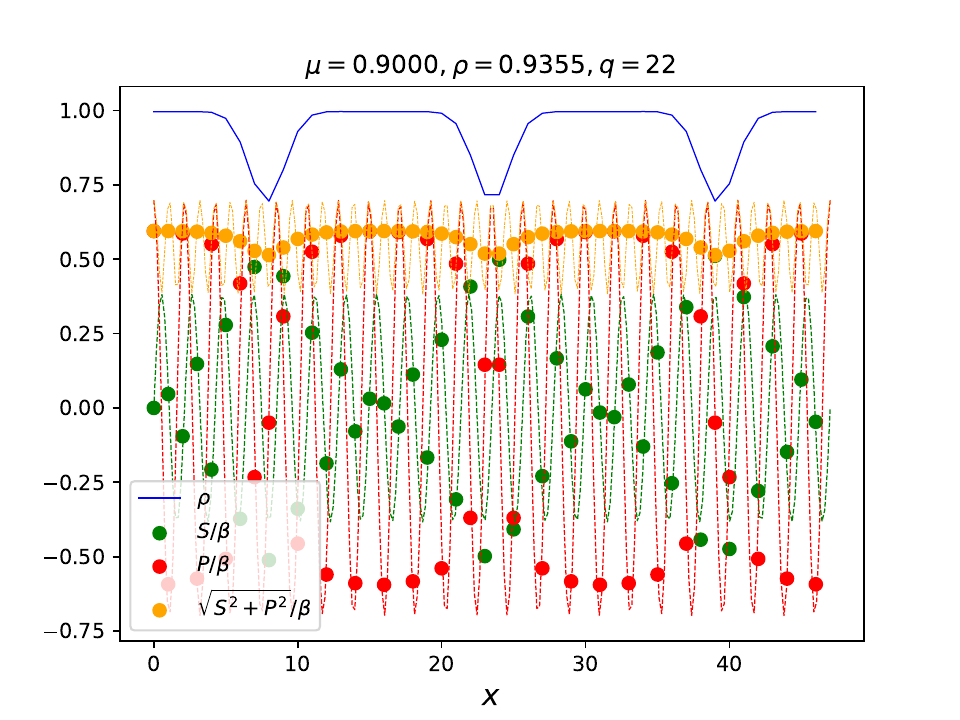}
\end{center}
\caption{Spatial profiles for fermion charge density $\rho(x)$ and condensates
${\cal S}(x),{\cal P}(x)$ for various $q,\mu$ with $L=47$, $\beta=1.6$. The dashed lines show the
auxiliary Ansatz (\ref{eq:chiral_spiral}).}
\label{fig:profile_4716}
\end{figure}
We begin by investigating the series of incompressible states characterised by
$0<q<q_{\rm max}$ for $\beta=1.6$, using the solution for $L=47$ portrayed in
Fig.~\ref{fig:GSbeta1647}. Fig.~\ref{fig:profile_4716} shows four
representative cases. The profile is calculated on a randomly chosen timeslice
$0<t<L_T-1$, but results are $t$-independent.
It is
reassuring that the resulting mean density $\bar\rho$ agrees with the value
derived from $\partial S/\partial\mu$ shown in Fig.~\ref{fig:GSbeta1647}.
As the wavenumber $q$ increases towards $q_{\rm max}$, $\rho(x)$ evolves from
being approximately spatially uniform to develop regular modulations,
interpreted as downward ``dips'' from half-saturation at $\rho a=1$, which are
correlated with the averaged condensate $\sqrt{{\cal S}^2+{\cal P}^2}$.
The number of dips is given by $n_{\lambda\over2}$ defined in (\ref{eq:SCS}).
The relation
between spatially-averaged  charge density $\bar\rho$ and $q$ is precisely that given in
(\ref{eq:chargedensity}). The number of charges contained in each modulation
\begin{equation}
{2q\over n_{\lambda\over2}}={\bar\rho a\over{1-\bar\rho a}}
\label{eq:modulation}
\end{equation}
is not constrained to be integer and can diverge in the thermodynamic limit as
$\bar\rho$ approaches half-saturation in the limit
$\mu a\to1_-$. This is quite distinct behaviour from a unit of charge being
localised on a kink, the scenario in the standard GN
model~\cite{Dashen:1975xh}.

\begin{figure}[htbp]
\begin{center}
\includegraphics[scale=0.45]{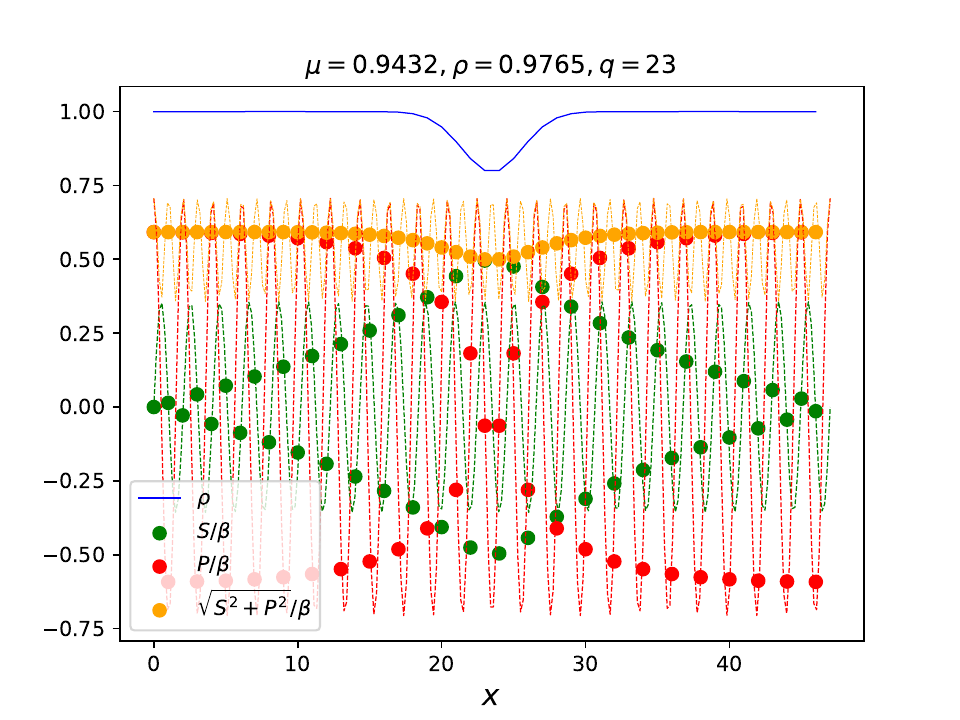}
\includegraphics[scale=0.45]{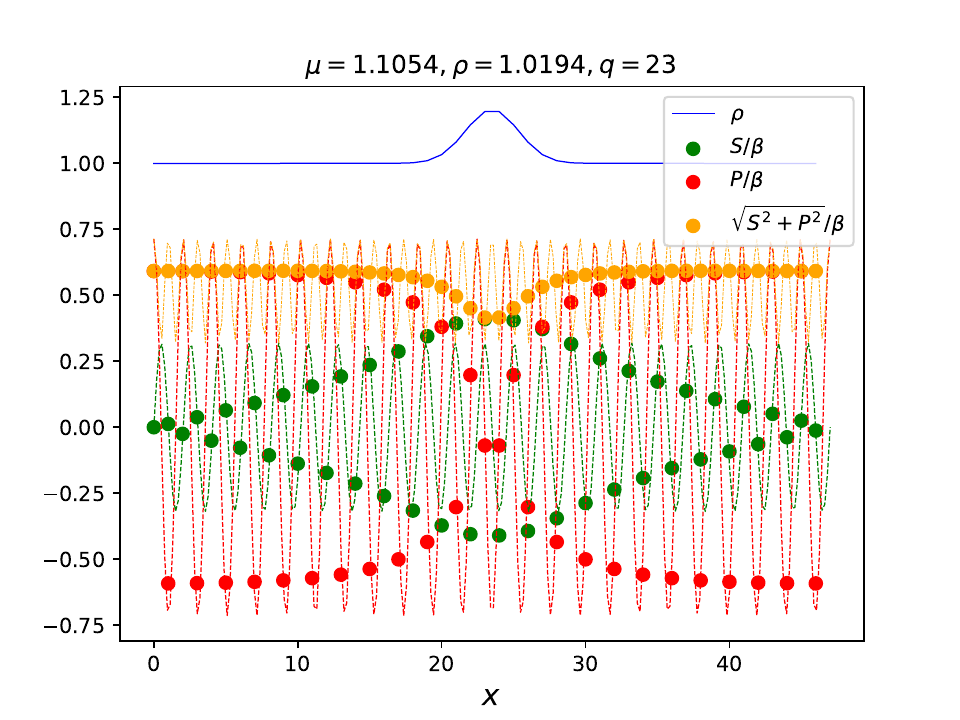}
\end{center}
\vspace{0.5cm}
\begin{center}
\includegraphics[scale=0.45]{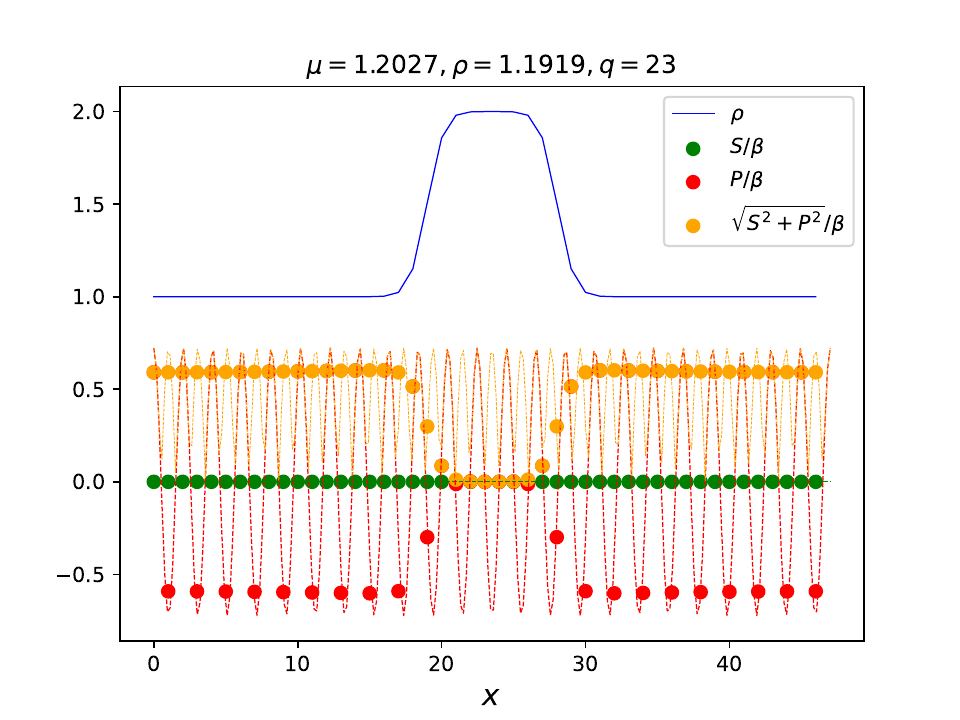}
\includegraphics[scale=0.45]{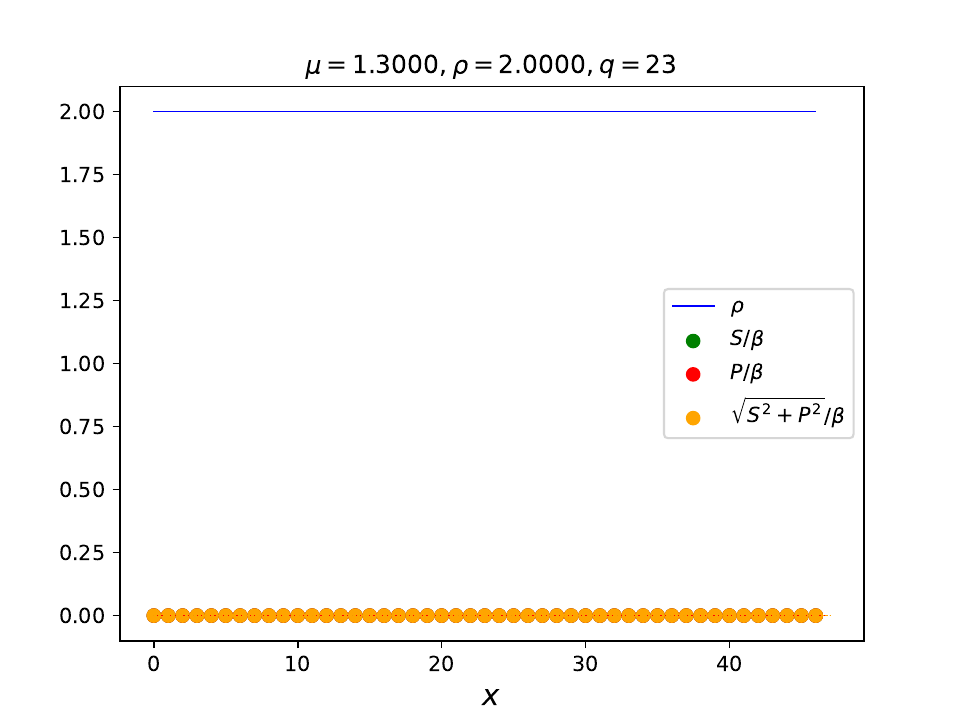}
\end{center}
\caption{Spatial profiles for fermion charge density $\rho(x)$ and condensates
$S(x),P(x)$ for various $\mu$ with $L=47$, $q=q_{\rm max}$, $\beta=1.6$.}
\label{fig:profile_q=23}
\end{figure}
Once $q=q_{\rm max}=(L-1)/2$, the system is no longer incompressible (see
Fig.~\ref{fig:GSbeta1647}) so $\rho$ can increase as $\mu$ is varied.
Fig.~\ref{fig:profile_q=23} shows profiles for four representative $\mu$s.
For the first three cases the profile is that of a deficit or excess of charge
sitting on a constant $\rho a=1$ background, respectively correlated or anti-correlated
with $\sqrt{{\cal S}^2+{\cal P}^2}$. The height/depth and width of the excess vary smoothly
with $\mu$. For $\mu a=1.3$ a fully-saturated
$\rho a=2$ system with homogeneous profile and vanishing condensates is
recovered, in
agreement with Fig.~\ref{fig:GSbeta1647}.  Qualitatively very similar profiles
are found at weak coupling, ie. $\beta=2.5$, throughout the interesting region
$0<\rho a<2$ indicated in Fig.~\ref{fig:beta25}.

Finally note that since the calculation of spatial profiles doesn't require a
determinant evaluation there is nothing to prevent the solutions for
$\Sigma_q,\Pi_q$ obtained with $L=2m-1$ being used to calculate profiles on a system of
spatial size $L=2m$ (of course, this no longer corresponds to an exact solution).
For $q<q_{\rm max}$ the relation (\ref{eq:SCS}) continues to hold,
and for $q=q_{\rm max}=m-1$ we obtain profiles with two equally-spaced regions of
charge deficit/excess, exemplified in Fig.~\ref{fig:profileq} below.

\subsection{The Case of $L$ Even}
\label{sec:Leven}
For even $L$ we can consider the state with $q=L/2$, ie.
\begin{equation}
\Sigma(x)=0;\;\;\;
\Pi(x)=\Pi(-1)^x.
\label{eq:staggered_condensate}
\end{equation}
Though not accessible for $L$ odd, {\em prima facie\/} this state seems a very natural endpoint to
the sequence for inhomogeneous states indexed by $q$. A further motivation 
is that its unit cell
consists of two lattice points, so the naturally saturated state of one
fermion per unit cell would yield the half-saturated state with $\rho a=1$.
A periodicity of two lattice spacings is a feature shared with staggered lattice
fermions, and the method to evaluate the free energy exploits tricks developed
in lattice QCD over 40 years ago~\cite{Kluberg-Stern:1983lmr}, in which new
fields $q,\bar q$ are defined on a lattice of twice the spacing labelled by
$y=\lfloor{x\over2}\rfloor$, with two additional indices each taking values 1,2.

In the $q$-basis the action with $a=1$ takes the form (see Appendix~\ref{app:psitoq} for
details)
\begin{eqnarray}
S=\sum_y\bar
q(y)&\biggl[&(\gamma_0\otimes\tau_1\otimes\mathbbm{1})
[q(y+\hat0)e^{\mu\over\xi}-q(y-\hat0)e^{-{\mu\over\xi}}
+2\sinh{\mu\over\xi}q(y)]\nonumber\\
&+&(\gamma_0\otimes
i\tau_3\otimes\bar\tau_2)[-q(y+\hat0)e^{\mu\over\xi}-q(y-\hat0)e^{-{\mu\over\xi}}+2\cosh{\mu\over\xi}q(y)]\nonumber\\
&+&{1\over\xi}(\gamma_1\otimes\mathbbm{1}\otimes\bar\tau_2)[q(y+\hat1)-q(y-\hat1)]\nonumber\\
&+&{1\over\xi}(\gamma_1\otimes\tau_1\otimes
i\bar\tau_3)[2q(y)-q(y+\hat1)-q(y-\hat1)]\nonumber\\
&-&{1\over\xi}(\mathbbm{1}\otimes\mathbbm{1}\otimes\bar\tau_2)[2q(y)+q(y+\hat1)+q(y-\hat1)]\nonumber\\
&+&{\over\xi}(\mathbbm{1}\otimes\tau_1\otimes
i\bar\tau_3)[q(y+\hat1)-q(y-\hat1)]\nonumber\\
&+&{4\over\xi}(1+m)(\mathbbm{1}\otimes\mathbbm{1}\otimes\mathbbm{1})q(y)+{4\over\xi}\tilde\Pi(y)(i\gamma_5\otimes\tau_1\otimes\bar\tau_1)q(y)\biggr].
\label{eq:s_qbasis}
\end{eqnarray}
Here $\vec\tau$ are Pauli matrices and $\bar\tau$ 
denotes the complex conjugate of $\tau$. In this form the action
is expressed purely in terms of a homogeneous condensate of strength $\tilde\Pi$
defined on the $y$-lattice: $\tilde\Pi(y)={1\over4}\sum_A(-1)^{A_1}\Pi(2x+A)$. 
$\tilde\Pi\not=0$ signals a staggered Aoki (SAoki) phase.
The
tensor product in each term defines a $8\times8$ matrix -- the first $2\times2$ component
of the product acts on the spinor indices of the original action
(\ref{eq:action}), while the other two components can be thought of as acting in
some emergent ``taste'' spaces. The main consequence is that the
contribution to the effective action defined by (\ref{eq:sq}) can be independently calculated for each
momentum mode on the $y$-lattice, labelled by a momentum variable
$(p_0,p_1)\in(-{\pi\over2},{\pi\over2}]^2$. The only zeros occur at $p=0$: all
consequences of fermion doubling are carried by the taste-algebra. The only
complication is that for fixed $p$ the action density is not readily
diagonalised, perhaps hinting at a violation of residual Lorentz invariance on the
$y$-lattice.

Fortunately it is numerically straightforward to diagonalise an
$8\times8$ matrix; for $\beta=2.5$, $L=38$ the resulting action density
$s_{19}(\mu)$ is plotted as a dash-dotted line in Fig.~\ref{fig:beta25}, 
lying below all the $s_q$ curves obtained with $L=37$.
Similarly, for $\beta=1.6$ and $L=48$, $s_{24}$
lies below all of the $s_{q>0}$ obtained for $L=47$. For even-$L$, therefore, the ground
state can be thought of either as a homogeneous pseudoscalar density on the
$y$-lattice, or as a staggered pseudoscalar condensate on the original $x$-lattice.
For $\beta=1.6$, $L=48$
the resulting $\tilde\Pi(\mu)$ and $\rho(\mu)$ are plotted as dash-dotted lines in
Fig.~\ref{fig:GSbeta1647}. When non-zero, $\Sigma_{q_{\rm min}}<\tilde\Pi<\Pi_{q_{\rm
min}}$, where $q_{\rm min}=13$ for $\beta=1.6$, $L=47$. The charge density jumps
discontinously from zero to half-saturation and then to full saturation.
The region of SAoki phase with $\tilde\Pi\not=0$ 
extends slightly further than the $L=47$ region with $\Pi_q\not=0$
at either end of the $\mu$-range. Another important distinction is that for even
$L$ the compressibility $\kappa=0$ across the whole region. Very similar conclusions can be drawn at
$\beta=2.5$, as shown in Fig.~\ref{fig:beta25}. For odd $L$, which includes the
case of $L$ prime where the ``exact'' free energy calculation is tractable, this
homogeneous state is obstructed by the presence of a (necessarily) odd number of
twists of the staggered chiral spiral as described above.

\begin{figure}[htbp]
\begin{center}
\includegraphics[scale=0.45]{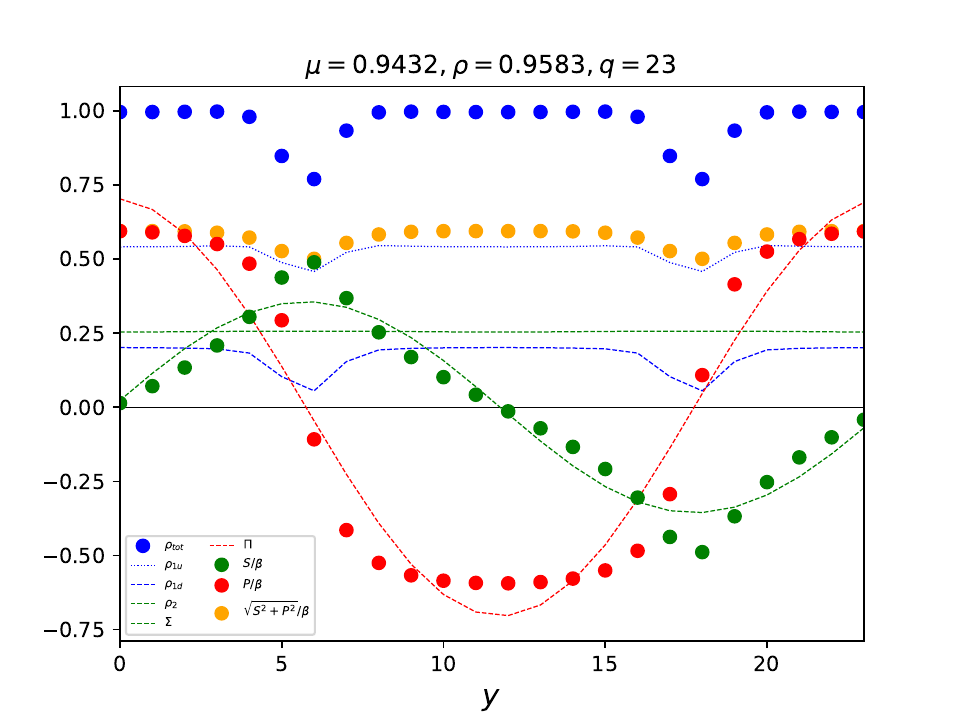}
\includegraphics[scale=0.45]{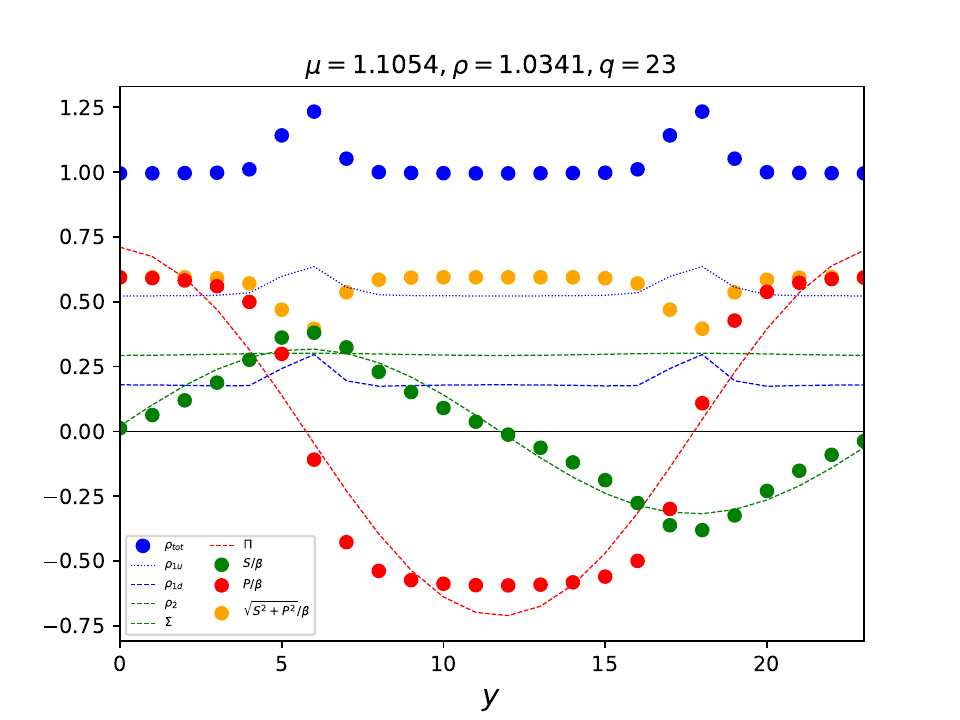}
\end{center}
\vspace{0.5cm}
\begin{center}
\includegraphics[scale=0.45]{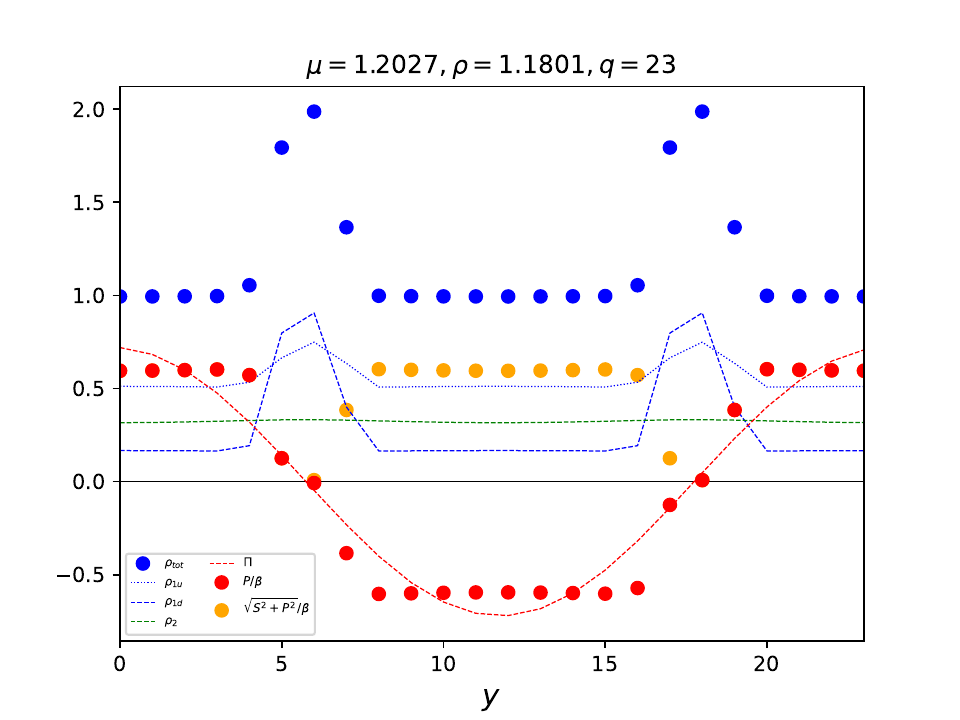}
\includegraphics[scale=0.45]{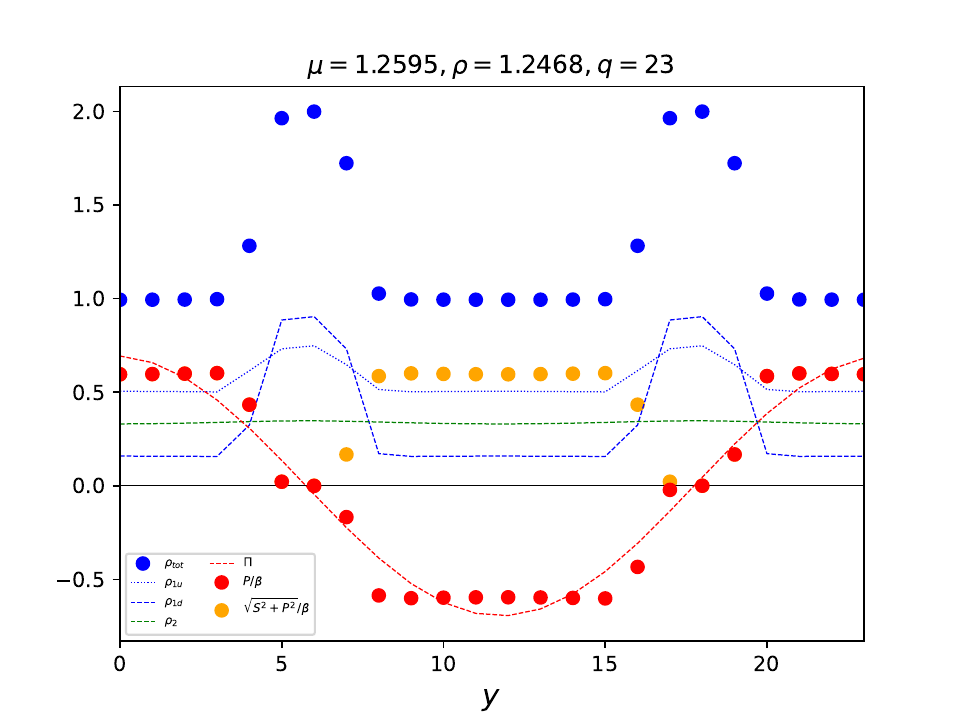}
\end{center}
\caption{Spatial profiles for fermion charge density $\rho(y)$ and condensates
${\cal S}(y),{\cal P}(y)$ for various $\mu$ with $L=48$, $q=23$, $\beta=1.6$.
Vanishing scalar data are omitted from the lower two panes.}
\label{fig:profileq}
\end{figure}
We can also use the $q$-basis action to calculate the charge distribution on
even $L$ using $q=L/2-1$, ie. introducing  a twist to induce two regions of
charge excess/deficit as $\mu$ is varied, using values of $\Sigma_{23},\Pi_{23}$
obtained with $L=47$.
The resulting profiles shown in
Fig.~\ref{fig:profileq} display localised charge lumps very similar in extent to those shown in
Fig.~\ref{fig:profile_q=23}, with the provisos that (i) the spatial resolution
is twice as coarse; (ii) The {\em Ansatz}
$\tilde\Pi(y)={1\over2}[(\Pi_{23}(2x)+\Pi_{23}(2x+1)]$
is slightly different to the original form (\ref{eq:chiral_spiral}); (iii) there are
two of them, although one might expect them to behave independently
as $L\to\infty$. Because the auxiliary {\em Ans\"atze\/} $\Sigma(y),\Pi(y)$ no longer feature an alternating
sign factor, an interesting comparison with the measured condensates
${\cal S}(y),{\cal P}(y)$ stands out more clearly. 
The auxiliary equations of motion predict ${\cal S}=\beta\Sigma$,
${\cal P}=\beta\Pi$, but the condensates in Fig.~\ref{fig:profileq} show clear
departures from
sinusoidal form. We speculate that the true ground state has a
profile much closer to that of ${\cal S},{\cal P}$ and must be represented as some linear
combinations of the plane wave modes (\ref{eq:chiral_spiral})
beyond the reach of the  determinantal calculation presented here. 
We have also
checked that homogeneous profiles, equivalent to calculating with $q=L/2$,
recover the equation of motion prediction ${\cal P}=\beta\Pi$ to 4 decimal places, 
but only by using values of $\Pi$
obtained from minimising the even-$L$ free energy using (\ref{eq:s_qbasis}),
a non-trivial consistency check of the $q$-basis formulation.

Further insight is gained by decomposing the charge density into
contributions from different taste combinations.
The charge density in the $q$-basis (again, a factor of $\xi$ has been
introduced to convert to spatial lattice spacing units) is
\begin{eqnarray}
\rho(y)&=&{1\over2}\bar
q(y)(\gamma_0\otimes\tau_1\otimes\mathbbm{1})[e^{\mu\over\xi}q(y+\hat0)
+e^{-{\mu\over\xi}}q(y-\hat0)+2\cosh{\mu\over\xi}q(y)]\nonumber\\
&+&{1\over2}\bar q(y)(\gamma_0\otimes
i\tau_3\otimes\bar\tau_2)[2\sinh{\mu\over\xi}q(y)
-e^{\mu\over\xi}q(y+\hat0)+e^{-{\mu\over\xi}}q(y-\hat0)]\nonumber\\
&\equiv&\left(\begin{matrix}\rho_{1u}(y)\\
\rho_{1d}(y)\end{matrix}\right)+\rho_2(y).
\label{eq:rhoq}
\end{eqnarray}
Here $\rho_{1u,d}$ come from the components projected out of the first term in
(\ref{eq:rhoq}) by
${1\over2}(\mathbbm{1}\otimes\mathbbm{1}\otimes(1\pm\bar\tau_3))$. The different
fractions are plotted as dashed lines in Fig.~\ref{fig:profileq}. There are
significant contributions to $\bar\rho$ from all three, but $\rho_2$ is completely insensitive
to the twist in the $\Pi$ condensate, while $\rho_{1d}$ gives a much greater
response than $\rho_{1u}$. 

\section{Discussion}
\label{sec:discussion}

\begin{figure}[hbtp]
\begin{center}
    \includegraphics[width=13.5cm]{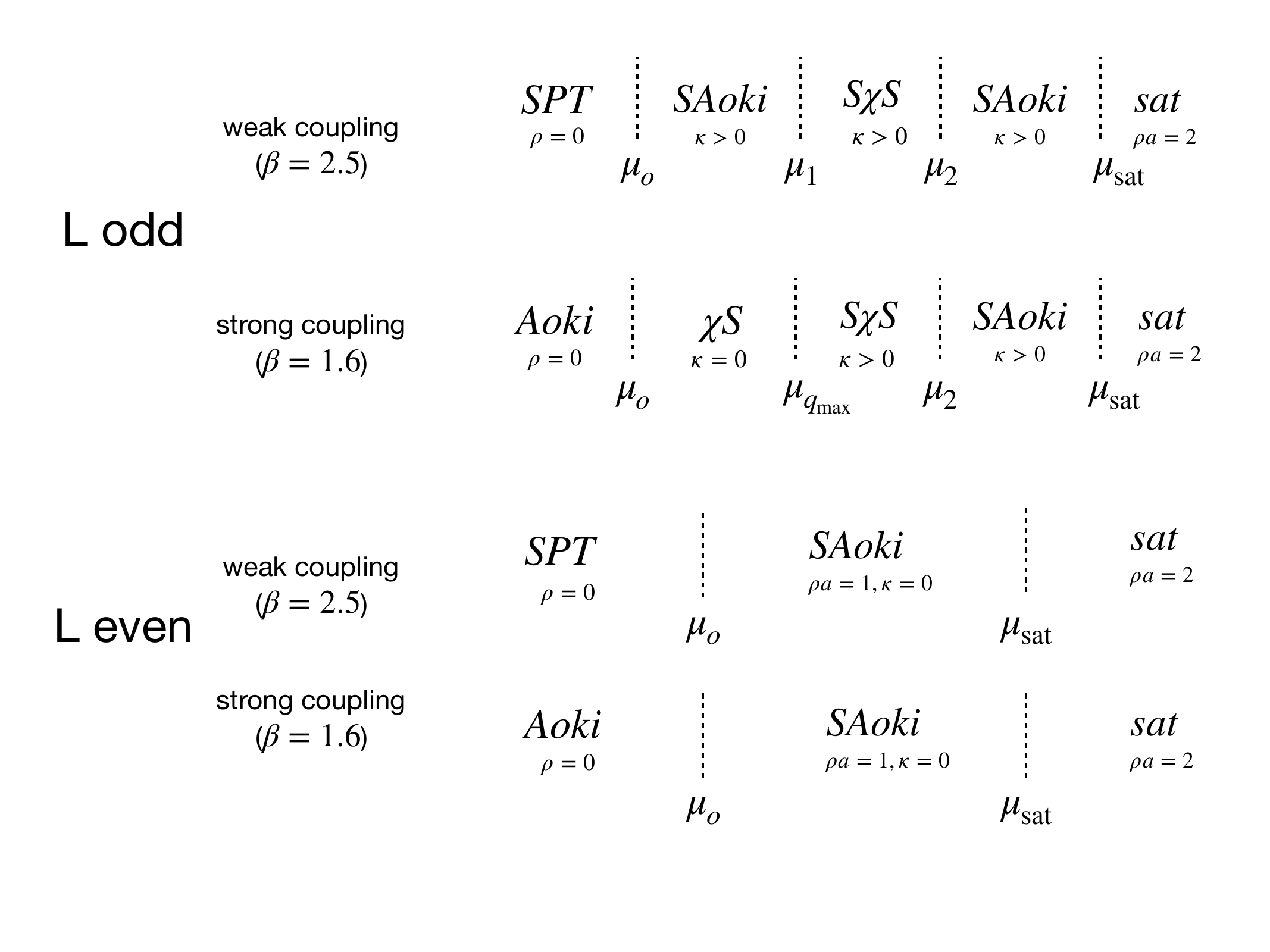}
\caption{Schematic outline of the phases of the GNW model with $ma=-1$ as $\mu$
increases to the right, showing distinct structures  for $L$ odd and $L$ even.}
\label{fig:phasesGNW}
\end{center}
\end{figure}
We have used large-$N$ methods, together with the chiral spiral {\em Ansatz}
(\ref{eq:chiral_spiral}), to predict the phase structure of the GNW model with
$ma=-1$ as chemical potential $\mu$ is varied. A rather rich tapestry of
spatially inhomogeneous phases has emerged, shown in Fig.~\ref{fig:phasesGNW};
their stability seems to be
critically dependent on where the lattice length $L$ is an odd or even integer.
Vertical dashed lines in the figure denote phase transitions, which are
first order in this approximation.
Let us enumerate them:

\begin{itemize}

\item{\bf SPT}: the symmetry-protected topological phase, described in further
detail in \cite{Bermudez:2018eyh}, is found below onset, ie. $\mu<\mu_o$ and
$\rho=0$, for weak coupling $g^2<g_c^2$. It has vanishing condensates
$\Pi_q=\Sigma_q=0$ and respects both parity (\ref{eq:parity}) and CBS
(\ref{eq:CBS}) symmetries.

\item{\bf Aoki}: the Aoki phase is also found below onset, but this time for
strong coupling $g^2>g_c^2$. It is characterised by a homogeneous pseudoscalar
condensate $\Pi_0\not=0$, and breaks parity but not CBS.

\item{\bf SAoki}: the staggered Aoki phase is found above onset, ie. $\mu>\mu_o$
and $\rho>0$ and has $\Pi_q\propto\delta_{q,q_{\rm
max}}$ and $\Sigma_q=0$, so breaks parity but not CBS. For odd $L$ the phase has
$\kappa>0$, but for even $L$ with $q_{\rm max}={L\over2}$ the pseudoscalar
condensate can be recast as a homogeneous condensate on the $y$-lattice 
and the state is exactly half-saturated (ie. one fermion per unit cell of size
$2a$) and incompressible.

\item{\bf$\boldsymbol{\chi}$S}: the inhomogeneous chiral spiral phases are found above onset
only for $L$
odd, characterised by $\Pi_q\not=0,\Sigma_q\not=0$ for $q\in[q_{\rm
min},q_{\rm max}-1]$. Unlike other other chiral spirals in the literature, since
$\Sigma_q<\Pi_q$ this one is elliptical in cross-section, similar to that
visualised in Fig.~16 of \cite{Cerezo-Roquebrun:2025zhu}.
The value of $q_{\rm min}/L$ is presumed to be
coupling dependent, with value $\approx0.27$ for $\beta=1.6$ as shown in
Figs.~\ref{fig:GSbeta16},\ref{fig:GSbeta1647}. The $\chi$S phase breaks both
parity and CBS, and is incompressible, although this may be modified in the
thermodynamic limit $L\to\infty$ when $\mu_{q}-\mu_{q-1}$ becomes infinitesimal.

\item{\bf S$\boldsymbol{\chi}$S}: the staggered chiral spiral 
is an inhomogeneous compressible phase found above onset only for $L$ odd with $\Pi_{q_{\rm
max}}\not=0,\Sigma_{q_{\rm max}}\not=0$. It breaks both parity and CBS.

\item{\bf sat}: the saturated phase occuring for $\mu>\mu_{\rm sat}$ is a
homogeneous phase with all fermion states fully occupied so that 
$\rho a=2$ (with our normalisation counting time doublers as an extra species), 
and $\kappa=\Pi_q=\Sigma_q=0$. Parity and CBS symmetries are respected.
 
\end{itemize}
The phases with $\rho>0$ (ie. all except SPT and Aoki) break Lorentz symmetry
due to the preferred rest-frame; the inhomogeneous  phases with $q\not=0$ (ie. SAoki,
$\chi$S, S$\chi$S) are not invariant under spatial translations of one lattice spacing.
Away from the central band $ma=-1$, it seems reasonable to surmise that all the
phases (with the exception of the saturated one) develop a homogeneous scalar
condensate $\Sigma_0\not=0$, although further calculations are needed to
substantiate this.  

In contrast to the study of the Gross-Neveu model with naive fermions presented
in ~\cite{Narayanan:2020uqt} there has been no discussion of the continuum
limit; a continuum limit of the GNW model requires one of the
choices $ma=0,-2$. In a continuum limit finite $q$ yields condensates varying
smoothly over many lattice spacings, so that scattering between different
doubler modes is unimportant, and the restriction of the numerical methods to
$L$ odd (indeed, prime) should not mask important physical aspects. In the GNW
case by contrast, condensates varying over the scale of a single lattice spacing
are important: for odd $L$ the incommensurate nature of the groundstate {\em
Ansatz} (\ref{eq:chiral_spiral}) has a decisive impact, opening up chiral spiral 
solutions which are not observed for even $L$, where instead there is an
extended region at half saturation with a staggered pseudoscalar condensate
which can be treated as a homogeneous ground state on the $y$-lattice using a recast
action (\ref{eq:s_qbasis}). Fig.~\ref{fig:beta25} illustrates that compared to
odd $L$ the even $L$
ground state has a considerably smaller effective action density over the
range $\mu\in(\mu_o,\mu_{\rm sat})$. The distinct behaviour manifest in 
odd and even $L$ is not regularly encountered in particle physics theory, being more
typical of spin chain models in condensed matter physics.

The charge density profiles for
systems with $q_{\rm max}=(L-1)/2$ as shown in
eg. Fig.~\ref{fig:profile_4716} bear a superficial resemblance 
to spatially-localised solitons. These states are
localised on kinks where the local density ${\cal S}^2+{\cal P}^2$ is a minimum, and are not
seen for $q=L/2$ with $L$ even, which has significantly lower free energy. Might
it be the case, however, that the $q=L/2$ SAoki  phase with
uniform charge density $\rho a=1$ is
unstable with respect to disruption by pair formation of charge lumps?
Assume that $L_{T}/\xi=48$ corresponds to a temperature sufficiently low 
that thermal corrections can be ignored and hence the system is in
its ground state. The action density $s$ is then the energy per lattice site
$E/L$. The free energy difference for a system of length $2L$ with $L\gg1$ prime consisting
of two $L$ systems bolted together, between a two-lump state and the homogeneous
SAoki state is then approximately
\begin{equation}
\Delta F\approx 2L\Delta s-TS_2(L)\approx 2L\Delta s-T\ln(L^p)
\label{eq:deltaf}
\end{equation}
where
\begin{equation}
\Delta s= s(L,q=(L-1)/2) - s(L+1,q=(L+1)/2)
\end{equation}
and $S_2$ is the entropy of a two-lump state;
the power $p$ ranges from 1 assuming the locations of the lumps
are highly correlated as a consequence of long-ranged interations, to 2 assuming
they can move around independently without changing the value of $s$.
Eq.~(\ref{eq:deltaf}) predicts that the fate of the homogeneous ground state
depends on how $\Delta s$ scales with $L$. Should $\Delta s(L)$ decrease (at least
as fast) as $L^{-1}$, which would be the case for a localised soliton state,
then for
$L\gapprox\exp(2\Delta s/Tp)$ the homogeneous state
must be disrupted to one of lower free energy by the formation of one or more charge lumps.

\begin{figure}[hbtp]
\begin{center}
    \includegraphics[scale=0.45]{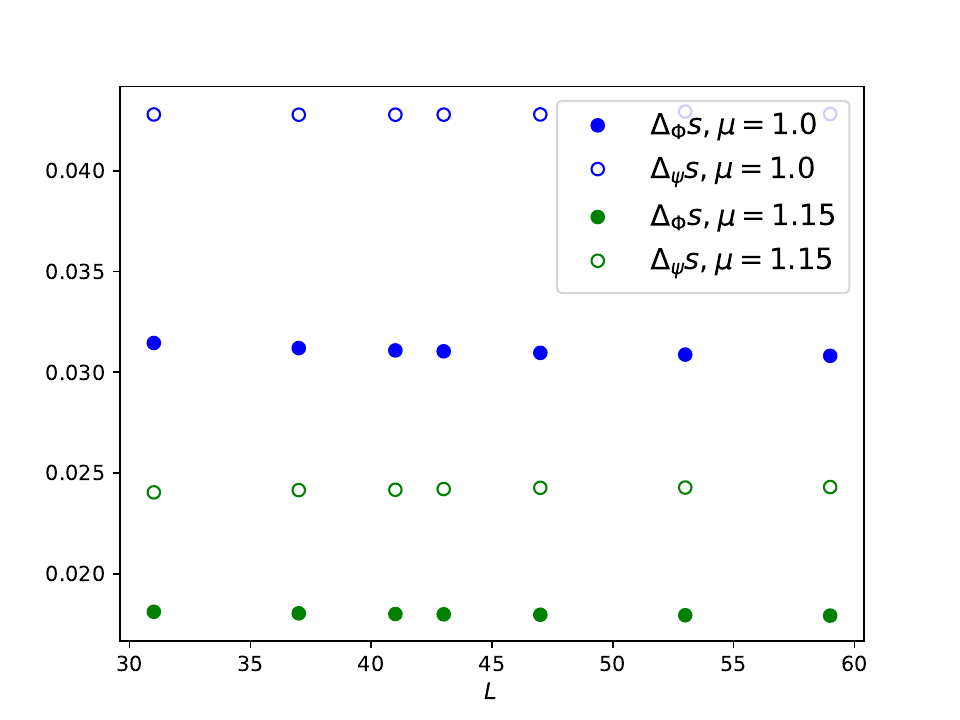}
    \includegraphics[scale=0.45]{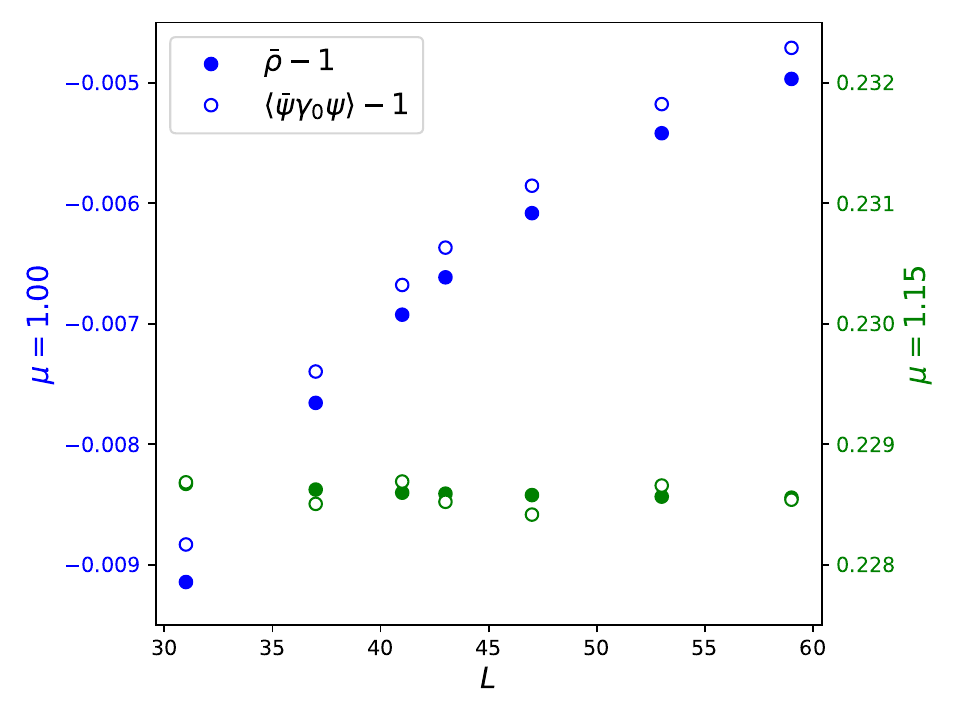}
\caption{(L) $\Delta s(L)$ and (R) $a\rho(L)-1$ for $\beta=2.5$ and $\mu=1.00,1.15$}
\label{fig:Lscaling}
\end{center}
\end{figure}
Fig.~\ref{fig:Lscaling}(L) shows this is not the
case; $\Delta s$ is insensitive to $L$. We present results both from minimising
free energy using the $\chi$S {\em Ansatz} (\ref{eq:chiral_spiral}),
denoted $\Delta_\Phi s$, and (using the equation of motion) replacing $\Sigma_q^2+\Pi_q^2$ with
$({\cal S}^2+{\cal P}^2)/\beta^2$ which should yield a more realistic profile, denoted
$\Delta_\psi s$.
Fig.~\ref{fig:Lscaling}(R) shows a similar analysis for mean charge density $\rho$
compared to the unit charge density of the homogeneous state. Again we plot
values obtained using both the derivative of the free energy density
$\bar\rho$, and by integrating the local density (\ref{eq:local_density}).
The differences between the two methods is reassuringly small, but there are
interesting systematic differences between $\mu=1.00$, where the vertical scale
shows the lump carries a
charge deficit, and $\mu=1.15$ where it carries an excess.
\begin{figure}[htbp]
\begin{center}
\includegraphics[scale=0.4]{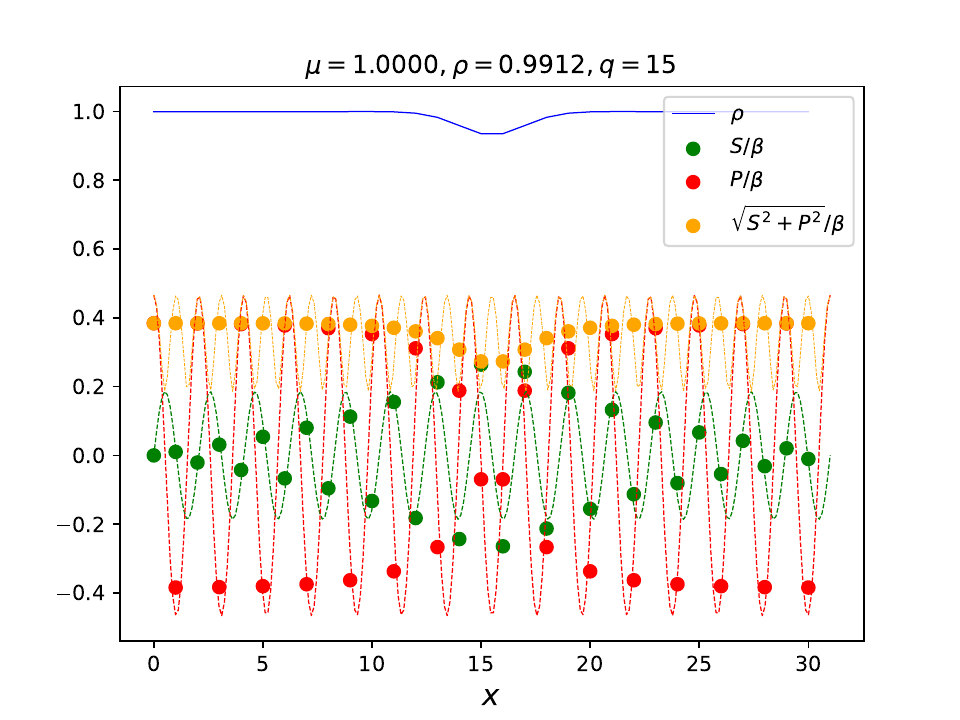}
\includegraphics[scale=0.4]{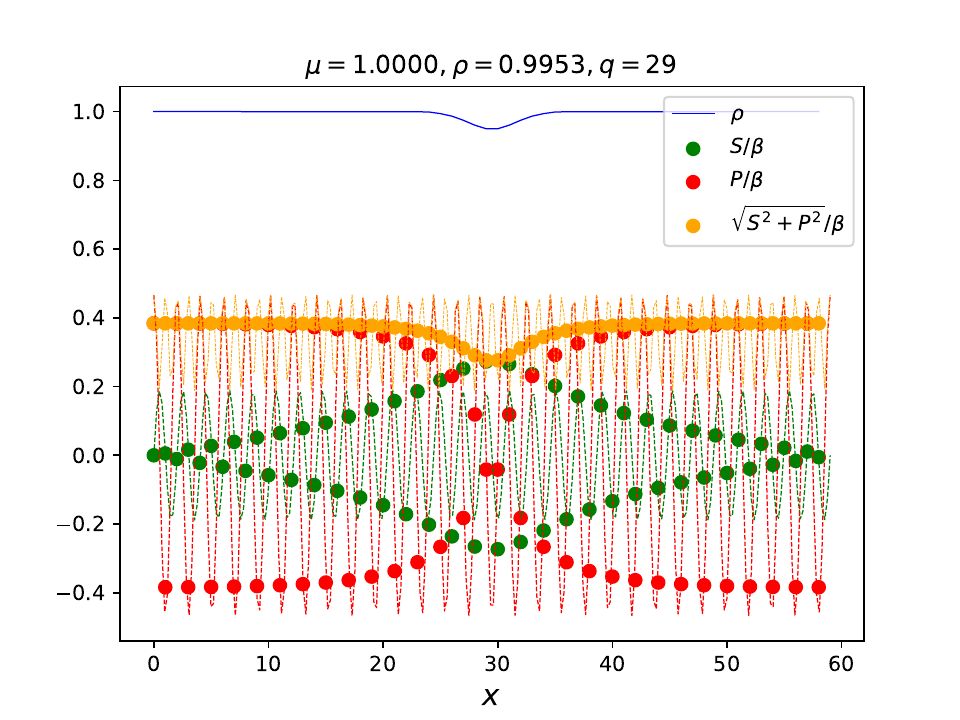}
\end{center}
\caption{Spatial profiles for fermion charge density $\rho(x)$ and condensate
${\cal S},{\cal P}$ for $q=q_{\rm max}$ on (L) $L=31$ and (R) $L=59$ with $\mu a=1$, $\beta=2.5$.}
\label{fig:profile_L3159}
\end{figure}
Fig.~\ref{fig:profile_L3159} gives visual confirmation; setting
$q=q_{\rm max}$ to yield a one-lump state on a lattice with $L$ prime
yields a profile which occupies a constant fraction of the lattice, ie. the
lump width is not fixed in lattice spacing units,
and $\Delta s$ stays fixed as $L$ increases. In effect $L\to\infty$ is some kind
of continuum limit for this system.

We conclude that the inhomogeneous states observed in the GNW model at non-zero
fermion density differ from those in conventional Gross-Neveu models in
several
essential respects: firstly, the fermion density is correlated not with kinks in
the order parameter field $\Pi$, but rather with the condensate amplitude
$\sqrt{\Sigma^2+\Pi^2}$; secondly as shown in (\ref{eq:modulation}) the number
of fermion charges localised on each modulation of the combined condensate
strength is not constrained to be integer and diverges in the thermodynamic
limit; thirdly the homogeneous SAoki phase observed for $L$ even is stable with
respect to dissociation into two disconnected charged lumps.

Finally, it is appropriate here to compare and contrast the large-$N$ prediction for
inhomogeneous GNW phases with those obtained variationally for $N=1$ using
an MPS {\em Ansatz\/} in \cite{Cerezo-Roquebrun:2025zhu}. MPS calculations in
the grand canonical ensemble with $L=128$ with open boundary conditions
mapped the phase diagram at $ma=-1$ in the $(\mu,g^2)$ plane, which in
distinction to the large-$N$ approach
enabled the population of edge states in the SPT phase to be identified. As
shown in Fig.~4 of \cite{Cerezo-Roquebrun:2025zhu},
bulk inhomogeneous phases characterised by wavenumber $q$ and charge density $\rho$ were found for
all $g^2>0$ in a region with $\mu_o(g^2)<\mu<\mu_{\rm sat}(g^2)$ 
lying between SPT/Aoki and sat phases (ie. depending on whether
$g^2<g_c^2$/$g^2>g_c^2$), satisfying  the
relation (\ref{eq:chargedensity}). 
However, the MPS
{\em Ansatz\/} assumes $\Sigma_q=0$, so the ground states found are distinct from the
$\chi$S states described here until $q=q_{\rm max}$ where the state coincides
with the even-$L$ SAoki phase. Chiral spiral solutions were only
found away from the central band, ie. with $ma\not=-1$.  

Next, charge density profiles calculated in fixed charge sectors were obtained in the canonical
ensemble~\cite{Cerezo-Roquebrun:2025zhu}, initially starting with just a single fermion; 
in this case distinct pictures emerged starting from SPT phase, where
charge density and associated condensates are concentrated on edge states,
compared to starting from Aoki phase, where a condensate kink smoothly
interpolates between $\pm\Pi_q$ over the whole lattice, and charge is localised in
a soliton centred on the kink. One advantage of this approach is that the plane
wave {\em Ansatz\/} (\ref{eq:chiral_spiral}), which is probably not
sufficiently expressive to capture the true ground state, is not needed.
For larger fermion number a Hilbert space
fragmentation causes the pattern simply to repeat itself over shorter and
shorter ranges, eventually accumulating
to form an SAoki phase. The relation between the local density $\rho(x)$ and the 
condensate profile ${\cal P}(x)$ is quite different to those found for odd $L$
shown in Figs.~\ref{fig:profile_4716},\ref{fig:profile_q=23}, where we have seen
there is no interpretation in terms of kinks and solitons.

\section*{Data Availability}
The python notebooks used to generate the results and figures are freely
available on request.

\section*{Acknowledgements}
I've enjoyed and benefitted from discussing this project with Ed Bennett, Alejandro Bermudez, Sergio
Cerezo-Roquebr\'un and Rajamani Narayanan.

\appendix

\section{Evaluation of $\mbox{det}D_c$}
\label{app:det}
To obtain a numerically tractable calculation of the
determinant of the $2L\times2L$ matrix $D_c$, we exploit its block
tridiagonal structure to use Lemma 1 of \cite{Molinari:2007}:
\begin{eqnarray}
{\rm det}D_c&=&(-1)^{2(L-1)}{\rm det}[T-\mathbbm{1}_4]{\rm
det}\left({i\over2}(-\Sigma_q+\gamma_5\Pi_q)\right)^L\nonumber\\
&=&\left({{\Pi_q^2-\Sigma_q^2}\over4}\right)^L{\rm det}[T-\mathbbm{1}_4],
\end{eqnarray}
where we have used the fact that $L$ is odd. The $4\times4$ matrix $T$ is given
by
\begin{equation}
T=T_{L-1}T_{L-2}\dots T_0;\;\;\;T_j=\left(
\begin{matrix}
-[{i\over2}(-\Sigma_q+\gamma_5\Pi_q)]^{-1}D_j &
-[{i\over2}(-\Sigma_q+\gamma_5\Pi_q)]^{-1}{i\over2}(\Sigma_q+\gamma_5\Pi_q) \cr
\mathbbm{1}_2 & 0
\end{matrix}\right)
\label{eq:Texpression}
\end{equation}
However, numerical stability when evaluating (\ref{eq:Texpression}) 
is compromised by the appearance of negative powers of the
condensate strength; this is addressed by defining~\cite{Narayanan:2020uqt}
\begin{equation}
T_j=\left(\begin{matrix} -{2\over\Pi_q} & 0\cr 0 & 1\end{matrix}\right)\bar T_j
\left(\begin{matrix} 1 & 0 \cr 0 & -{2\over\Pi_q}\end{matrix}\right)
\end{equation}
We arrive at
\begin{equation}
{\rm det}D_c=\left({2\over\Pi_q}\right)^{2L}(1-\delta_q^2)^L{\rm det}\left[\bar
T-\left(-{\Pi_q\over2}\right)^L\right],
\end{equation}
with $\bar T$ defined in (\ref{eq:Tbar}):
${\rm det}\bar T_j={\Pi_q^4\over2^4}$ so that ${\rm det}\bar
T=\left({\Pi_q\over2}\right)^{4L}$. Next use the expression for the
characteristic polynomial of a $4\times4$ matrix written in terms of its trace,
determinant and inverse to write
\begin{eqnarray}
{\rm det}D_c&=&(1-\delta_q^2)^L\Biggl\{
-\left(1-\left({\Pi_q\over2}\right)^{2L}\right)^2-\left(-{\Pi_q\over2}\right)^L{\rm
tr}\bar T-\left(-{\Pi_q\over2}\right)^{3L}{\rm tr}\bar T^{-1}\nonumber\\
&+&{1\over2}\left[
{\rm det}(\bar T-\mathbbm{1}_4)+{\rm det}(\bar T+\mathbbm{1}_4)\right]\Biggr\}.
\end{eqnarray}
Noting that $\tilde T_j$ defined in (\ref{eq:tildeT}) satisfies
$\tilde T_j\bar T_j=\bar T_j\tilde T_j={\Pi_q^2\over4}\mathbbm{1}_4$,
we arrive at the final
expression (\ref{eq:detDc}), requiring just the evaluation of determinants of $4\times4$
matrices, 
and containing only positive powers of $\Pi_q$:

To prove that $\sum_{k_0}\ln{\rm det}D_c(k_0,k_1,\mu)$ is
real, first note that $k_0^\prime = -\pi(2n_0+1)\xi/L_Ta$ is also included in the set of
temporal modes to be summed over in (\ref{eq:sq}).
For homogeneous condensates the reality of the effective action immediately
follows from (\ref{eq:s0}), since every term in the sum over $k_0$ is
accompanied by its complex conjugate. In the inhomogeneous case, noting that $\gamma_0$ is
real and $\gamma_1$ pure imaginary we surmise the property
\begin{equation}
D_j(k_0^\prime,\mu)=D_j^*(k_0,\mu)\;\;\;\Rightarrow\;\;\;(-iD_j(k_0^\prime,\mu))=-(-iD_j(k_0,\mu))^*.
\label{eq:sign_symmetry}
\end{equation}
It is straightforward to
show that the product of a
string of an odd number of $\bar T_j$ matrices (\ref{eq:Tbar}) is of the form
\begin{equation}
\bar T=\left(\begin{matrix} E_{11}  & O_{12} \cr
O_{21} & 
E_{22}\end{matrix}\right),
\end{equation}
where the $E_{ij}$ contain only even powers of $-iD_j$ and $O_{ij}$
only odd. Therefore every term in both ${\rm tr}\bar T$ and ${\rm det}(\bar
T\pm\mathbbm{1}_4)$
(and ${\rm tr}\tilde T$, with a trivial extension of the argument)
contains only even powers of $-iD_j$, and hence the minus sign in the second
equality in (\ref{eq:sign_symmetry}) has no physical relevance in the expression
(\ref{eq:detDc}) for ${\rm det}D_c$. This argument requires the
diagonal terms to be  $E$ rather than $O$ and does not hold
for $L$ even. The reality of
$s_q$ follows on summing over $k_0$.

\section{Transformation to the $q$-basis}
\label{app:psitoq}
To start, rewrite the action in terms of fields defined a lattice of
double the spacing:
\begin{equation}
\Psi_A(y)=\Psi(2x+A);\;\;\;
\bar\Psi_A(y)=\bar\Psi(2x+A),
\end{equation}
where $A\in\{(0,0),(0,1),(1,0),(1,1)\}$.
After some rearrangement we obtain
\begin{eqnarray}
S={1\over4}&\sum_{y,A}&\bar\Psi_A(y)\gamma_0[\Psi_{\hat
A}(y+\hat0)e^{\mu\over\xi}-\Psi_{\hat A}(y-\hat0)e^{-{\mu\over\xi}}+2\Psi_{\hat
A}(y)\sinh{\mu\over\xi}]\nonumber\\
&+&\bar\Psi_A(y)\gamma_0(-1)^{A_0}[-\Psi_{\hat
A}(y+\hat0)e^{\mu\over\xi}-\Psi_{\hat A}(y-\hat0)e^{-{\mu\over\xi}}+2\Psi_{\hat
A}(y)\cosh{\mu\over\xi}]\nonumber\\
&+&{1\over\xi}\bar\Psi_A(y)\gamma_1[\Psi_{\tilde
A}(y+\hat1)-\Psi_{\tilde A}(y-\hat1)]\nonumber\\
&+&{1\over\xi}\bar\Psi_A(y)\gamma_1(-1)^{A_1}[-\Psi_{\tilde
A}(y+\hat1)-\Psi_{\tilde A}(y-\hat1)+2\Psi_{\tilde A}(y)]\nonumber\\
&+&{1\over\xi}\bar\Psi_A(y)[-\Psi_{\tilde
A}(y+\hat1)-\Psi_{\tilde A}(y-\hat1)-2\Psi_{\tilde A}(y)]\nonumber\\
&+&{1\over\xi}\bar\Psi_A(y)(-1)^{A_1}[\Psi_{\tilde
A}(y+\hat1)-\Psi_{\tilde A}(y-\hat1)]\nonumber\\
&+&{4\over\xi}\bar\Psi_A(y)[1+m+i\gamma_5(-1)^{A_1}\Pi]\Psi_A(y),
\end{eqnarray}
with $\hat A=A+\hat0\mod2$, $\tilde A=A+\hat1\mod2$.

Next transform to a $q$-basis defined by
\begin{eqnarray}
q^{p\alpha a}(y)={1\over\surd2}\sum_A\Gamma_A^{\alpha a}\Psi_A^p(y)&;&\;\;\;
\Psi_A^p(y)=\surd2\Gamma_A^{\dagger a\alpha}q^{p\alpha a}(y)\nonumber\\
\bar q^{p\alpha a}(y)={1\over\surd2}\sum_A\bar\Psi_A^{p a\alpha}(y)\Gamma_A^{\dagger a\alpha}&;&\;\;\;
\bar\Psi_A^p(y)=\surd2\bar q^{p a \alpha}(y)\Gamma_A^{\alpha a},
\end{eqnarray}
where $p$ is the original spinor index of the $\Psi$ fields in (\ref{eq:action})
and the $2\times2$ matrices $\Gamma_A$ are given by
\begin{equation}
\Gamma_A\equiv(\tau_1)^{A_0}(\tau_2)^{A_1},
\end{equation}
where $\tau$ are Pauli matrices. They satisfy orthogonality relations
\begin{equation}
{1\over2}\sum_A\Gamma_A^{\alpha a}\Gamma_A^{\dagger
b\beta}=\delta^{\alpha\beta}\delta^{ab};\;\;\;
{1\over2}\Gamma_A^{\dagger b\beta}\Gamma_{A^\prime}^{\beta
b}=\delta_{A,A^\prime}.
\label{eq:ortho}
\end{equation}
Summing over $A$ using (\ref{eq:ortho}) recovers the action (\ref{eq:s_qbasis}).

\end{document}